\pdfoutput=1
\documentclass[a4paper,11pt]{article}
\usepackage[left=2.2cm,right=2.2cm,top=2cm,bottom=2.5cm]{geometry}

\usepackage{graphicx,psfrag,epsf,color}
\usepackage{amsmath,amssymb,amsfonts,mathtools}
\usepackage{hyperref}
\usepackage{array}
\usepackage{bm} 
\usepackage{cite}
\usepackage{multirow}
\usepackage{rotating}
\usepackage{slashed}
\usepackage{textcomp}
\usepackage{stmaryrd}
\usepackage{braket}
\usepackage{xcolor}
\usepackage{float}

\renewcommand{\arraystretch}{1.25}

\newcounter{MBQ}

\newcommand{\lessim}{\mbox{\raisebox{-3pt}{$\stackrel{<}{\sim}$}}}

\newcommand{\be}{\begin{equation}}
\newcommand{\ee}{\end{equation}}
\newcommand{\bea}{\begin{eqnarray}}
\newcommand{\eea}{\end{eqnarray}}
\newcommand{\bi}{\begin{itemize}}
\newcommand{\ei}{\end{itemize}}
\newcommand{\ben}{\begin{enumerate}}
\newcommand{\een}{\end{enumerate}}
\newcommand{\bt}{\begin{tabular}}
\newcommand{\et}{\end{tabular}}

\newcommand{\phiB}{\phi_+}

\def \e {\mbox{e}}

\def \matrix #1 {\left(\begin{array}{cc} #1 \end{array}\right)}

\def \e  {\mathop{\rm e}\nolimits}

\def\II{\hbox{{1}\kern-.25em\hbox{l}}}
\def \Li{\mathop{\rm Li}\nolimits}

\newcommand \vev [1] {\langle{#1}\rangle}

\numberwithin{equation}{section}

\begin{document}
\allowdisplaybreaks

\begin{titlepage}

\begin{flushright}
{\small
TUM-HEP-1626/26\\
CERN-TH-2026-363\\
ZU-TH 62/26\\
December 23, 2026
}
\end{flushright}

\vskip0.6cm
\begin{center}
{\Large \bf 
Euclidean correlators as probes of the \texorpdfstring{$B$}{B}-meson light-cone\\[0.05cm] distribution amplitude\\[0.2cm]
}
\end{center}

\vspace{0.45cm}
\begin{center}
{\sc Martin~Beneke$^{a}$, Philipp~B\"oer$^{b}$, Vladimir~M.~Braun$^{c}$, Yao~Ji$^{d,e}$ \\ and Jan-Niklas Toelstede$^{f,g}$}\\[6mm]

{\it ${}^a$Physik-Department T31,
James-Franck-Stra\ss e~1,\\ 
Technische Universit\"at M\"unchen,
D--85748 Garching, Germany}\\[2mm]

{\it $^b$CERN, Theoretical Physics Department, CH--1211 Geneva 23, Switzerland}\\[2mm]

{\it ${}^c$Institut f\"ur Theoretische Physik,\\ Universit\"at Regensburg, D--93040 Regensburg, Germany}\\[2mm]

{\it ${}^d$School of Science and Engineering, The Chinese University of Hong Kong, Shenzhen 518172, China}\\[2mm]

{\it ${}^e$South China Center for Particle and Nuclear Physics, Southern Center for Nuclear-Science Theory (SCNT), Institute of Modern Physics, Chinese Academy of Sciences, Huizhou 516000, China  }\\[2mm]

{\it ${}^f$Physik-Institut, Universit\"at Z\"urich, CH--8057 Z\"urich, Switzerland}\\[2mm]

{\it ${}^g$PSI Center for Neutron and Muon Sciences, CH--5232 Villigen PSI, Switzerland}
\end{center}

\vspace{0.55cm}
\begin{abstract}
\vskip0.2cm\noindent
We explore the possibility of constraining the $B$-meson light-cone distribution amplitude (LCDA) $\phiB(\omega)$ and its first inverse moment from future lattice calculations of Euclidean current correlation functions. More precisely, we study $B \to \gamma^*$ form factors at large photon energies $E_{\gamma}$ (including $E_\gamma>m_B/2$) and Euclidean virtualities $p^2<0$, for which the leading term in the $1/m_B$ and $1/E_{\gamma}$ expansion is theoretically well understood. Our analysis includes $\mathcal{O}(\alpha_s)$ radiative corrections to the leading-power term, as well as higher-twist contributions at leading order. We also use a dispersive sum rule to estimate the soft power correction from large distances $x^2\sim 1/\Lambda_{\rm QCD}^2$, which turns out to be numerically suppressed for non-zero $p^2$ and larger $E_\gamma$. This significantly enhances the sensitivity of Euclidean correlators to $\phiB(\omega)$. Since lattice calculations of these correlators provide ``pseudo-measurements'' of the form factors, including kinematics not accessible to experiments, the results of this work suggest a promising new approach to constraining the $B$-meson LCDA from lattice calculations. Given the prospect of future lattice studies, we also  study correlation functions with (pseudo-)scalar currents, which turn out to be less sensitive to $\phi_+(\omega)$ than the (axial-)vector case, but can provide control channels.
\end{abstract}
\end{titlepage}


\section{Introduction}
\label{sec:Introduction}

Exclusive $B$-meson decays into light and energetic final-state particles provide important constraints on fundamental parameters of the Standard Model, and are used as probes of new physics. 
The QCD factorization approach~\cite{Beneke:1999br,Beneke:2000ry,Beneke:2001ev} (QCDF) allows one to disentangle short-distance from long-distance contributions in such decays through the heavy-quark and light-cone expansions. In this way the non-perturbative effects are separated from perturbatively calculable quantities, and are incorporated in 
hadronic functions that parametrize light-like correlations between the constituents of the involved particles. 

The leading-twist $B$-meson light-cone distribution amplitude (LCDA) $\phiB(\omega;\mu)$~\cite{Grozin:1996pq,Beneke:1999br,Beneke:2000wa} is of particular importance in this context. It is defined by a light-ray matrix element in heavy-quark effective theory (HQET),
\begin{align}
\label{eq:BLCDA}
\bra{0} \bar{q}_s(tn_-) [tn_-,0] \slashed{n}_-\gamma_5 h_v(0)\ket{\bar{B}_v}  
&= \, i F_{B}(\mu) \int_0^\infty \! d\omega \,e^{-i \omega t} \,
\phiB(\omega;\mu) \,. 
\end{align}
Here $\bar q_s$ is the soft light antiquark field (i.e. its momentum is of the order of $\Lambda_{\rm QCD}$), $n^\mu_-$ is a light-like reference vector, and $[tn_-,0]$ denotes a finite-distance Wilson line of soft gluon fields. Furthermore, $F_B(\mu)$ is the scale-dependent $B$-meson decay constant in the static limit. Phenomenologically, the most important parameter is the first inverse moment,
\begin{align}
    \lambda_B^{-1}(\mu) = \int_0^\infty \frac{d\omega}{\omega} \, \phiB(\omega;\mu) \,,
\label{eq:lambdaB}
\end{align}
which enters the calculation of typical observables at leading order. 
Numerical estimates of $\lambda_B$  range from $200$ MeV preferred by non-leptonic decays~\cite{Beneke:2003zv,Beneke:2009ek} to $460\pm 110$ MeV from a QCD sum rule analysis complemented by some additional assumptions~\cite{Braun:2003wx}.

The radiative leptonic decay $B\to\gamma \ell\nu_\ell$ of the charged $B$ meson 
at large photon energies $E_\gamma \gg \Lambda_{\rm QCD}$ is the simplest decay that probes the light-cone structure of the $B$ meson~\cite{Descotes-Genon:2002crx, Lunghi:2002ju,Bosch:2003fc}, and is well suited, in principle, for determining the inverse moment $\lambda_B^{-1}(\mu)$ from experiment~\cite{Beneke:2011nf}. 
In this respect, this decay represents the analogue of the $\gamma\gamma^\ast \to \pi$ 
form factor, which is a sensitive probe of the inverse moment of the pion LCDA. 
In practice, this program is very challenging.  On the one hand, precision measurements
of the radiative decay $B\to\gamma \ell\nu_\ell$ are difficult because of its small branching fraction and neutral final-state particles. On the other hand, since the $b$-quark mass is not very large, the leading-power QCDF calculations are not sufficiently accurate and have to be complemented by power-suppressed corrections.  Such corrections arise not only from $B$-meson LCDAs of higher twist but also from the region of very small light-quark momentum $\omega = \mathcal{O}(\Lambda_{\rm QCD}^2/m_b)$. 
The leading power corrections of order $\Lambda_{\rm QCD}/E_\gamma$ and $\Lambda_{\rm QCD}/m_b$ have been studied intensively in recent years
\cite{Beneke:2011nf,Braun:2012kp,Wang:2016qii,Wang:2018wfj,Beneke:2018wjp,Beneke:2021rjf,Wang:2021yrr,Janowski:2021yvz,Cui:2023yuq}
but, necessarily, involve extra parameters and a certain model dependence, which limit the potential accuracy of this approach. 
Complementary to the radiative leptonic decay, the parameter $\lambda_B$ can also be constrained by measurements of the four-lepton decay $B \to \ell \bar{\nu}_\ell \ell \bar{\ell}$~\cite{Bharucha:2021zay,Beneke:2021rjf,Wang:2021yrr}.  Existing experimental data from Belle  \cite{Belle:2018jqd} and LHCb \cite{LHCb:2026clt} put weak lower bounds on $\lambda_B$.

Lattice QCD simulations provide an alternative approach to determining hadronic parameters from first principles, but matrix elements of light-ray operators are not directly accessible in Euclidean space. A general strategy is therefore to design  
correlation functions which, on the one hand, can be calculated on a lattice with sufficient precision, and, on the other hand, are related to the light-cone distributions of interest via factorization theorems in the continuum (e.g. collinear or transverse-momentum-dependent factorization).
A proposal that has received much attention in the past few years 
considers quasi- or pseudo-parton distributions defined by 
matrix elements at space-like instead of light-like separations~\cite{Ji:2013dva,Ji:2014gla,Radyushkin:2017cyf}.
It is well known that in experimental studies a large accelerator energy is needed to probe parton distributions in a broad range of momentum fractions.
For the same reason, in the quasi-/pseudo-distribution approach (see also Ref.~\cite{Braun:2007wv}) hadrons need to be created with large momentum on the lattice, which is difficult to achieve in practice. This method has been tested and applied successfully, for example, to parton distributions and the pion light-cone distribution amplitude, see e.g.~Refs.~\cite{Zhang:2017bzy,LatticeParton:2022zqc,Baker:2024zcd,Kovner:2024pwl,LatticeParton:2026hce}.

Several works~\cite{Wang:2019msf,Zhao:2020bsx,Xu:2022guw} have proposed this strategy to define a $B$-meson quasi-distri\-bution function $\varphi_+(\xi;\mu)$ by a matrix element analogous to~\eqref{eq:BLCDA}, but with the light-quark field evaluated at a Euclidean space-time point $t n_3$, where $n_3^\mu = (0,0,0,1)$.
The quasi-LCDA defined in this way can be perturbatively matched onto $\phiB(\omega;\mu)$, but the lattice calculation would require creating boosted Wilson lines, which is difficult. Another approach~\cite{Han:2024fkr,LatticeParton:2024zko,Gao:2026wki,LPC:2026ffe} 
defines the quasi-LCDA of the $B$ meson in QCD as
\begin{align}
\tilde\varphi(x,P^z) &=
\int \frac{dz}{2\pi}\, e^{ixP^z z}
\langle 0 | \bar q(z) \Gamma [z,0] b(0) |\bar{B}(P^z)\rangle
\end{align}
and relates it to the HQET $B$-meson LCDA~\eqref{eq:BLCDA} by a two-step matching procedure, which employs the scale hierarchy $P^z \gg m_B \gg \Lambda_{\rm QCD}$. To suppress power corrections in $m_B/P^z$ and to gain sensitivity to the shape of the LCDA, the simulation of ultra-relativistic $B$ mesons is necessary in this approach. In addition, potentially sizeable power corrections in the inverse heavy-quark mass $\Lambda_{\rm QCD}/m_Q$ arising in the second matching step from the QCD LCDA onto the HQET one~\cite{Beneke:2023nmj} have yet to be systematically investigated. This is of particular relevance as existing lattice calculations do not directly simulate $B$ mesons and are instead performed in the $D$-meson mass regime.

Yet another possibility is to calculate the form factors for the decay $B\to\gamma \ell \nu_\ell$ on the lattice \cite{Desiderio:2020oej,Giusti:2023pot,Giusti:2025ibe}, the advantage being that ultra-relativistic $B$-mesons are not needed and the relation to the $B$-meson LCDA is 
well understood for photon energies $E_\gamma \sim \mathcal{O}(m_b)$, \emph{including} an estimate of subleading power corrections in $1/m_B$ and $1/E_\gamma$. Rather than probing the $B$-meson LCDA directly, this approach constrains its parameters through specific inverse moments. In the present work, we generalize this idea and initiate a study of correlation functions of the form
\begin{equation}
\label{eq:T}
T(p,q) = \int \! d^4 x \, e^{i p \cdot x} \bra{0} {\cal T} \left\{ j(x), j_B(0) \right\} \ket{\bar{B}(p+q)} \,, 
\end{equation}
in the Euclidean region, $p^2 < 0$, and at photon energies above the physical kinematic limit $m_B/2$. Here $j_B(0)$ represents a generic $b \to u$ current and $j(x)$ a flavour-diagonal current. Lattice simulations provide pseudo-data in place of experimental measurements and therefore allow a variety of independent current correlation functions to constrain $\phiB(\omega;\mu)$. For example, replacing $j(x)\to j_{\rm em}^\mu(x)$ and $j_B(0) \to j_{\rm weak}^\nu(0)$, with the electromagnetic current and the flavour-changing $V-A$ weak current,
\begin{equation}
\label{eq:jVA}
 j^\mu_{\rm em} = \sum_{q\neq t} e_q \, \bar{q} \gamma^\mu q \,, \qquad \text{and} \qquad j^\nu_{\rm weak} = \bar{u} \gamma^\nu (1-\gamma_5) b \,,   
\end{equation}
respectively, corresponds to the hadronic tensor $T_{VW}^{\mu \nu}(p,q)$ that defines the form factors for $B\to \gamma^*\ell\nu_\ell$ decays with an off-shell photon, $p^2 \not=0$. In lattice calculations it is indeed possible~\cite{Giusti:2025ibe} to determine the corresponding invariant amplitudes (form factors) for an off-shell photon with $p^2<0$ or photon energy (in the $B$-meson rest frame) $E_\gamma > m_B/2$, neither of which is accessible experimentally. 
In addition, correlation functions that are not realized by physical processes in Nature can be simulated on the lattice, providing additional access to the $B$-meson LCDA with independent theoretical uncertainties. They may serve as control channels for estimates of power corrections, which inevitably involve some degree of model dependence. As an example, in this work we consider the (pseudo-)scalar currents $j(x) \to j_5(x)$ and $j_B(0) \to j_{S}(0)$, where
\begin{equation}
\label{eq:jSP}
 j_5 = \sum_{q\neq t} e_q \, \bar{q} \gamma_5 q \,, \qquad \text{and} \qquad j_{S} = \bar{u}  b \,.    
\end{equation}

The approach pursued here is based on matching lattice computations of Euclidean correlation functions to the calculation of their continuum counterparts with the methods of QCD factorization, which expresses them in terms of the $B$-meson LCDA. This paper presents an analysis of the relevant continuum aspects with the eventual goal of obtaining information on $\phiB(\omega)$ from the comparison to lattice data. It extends previous work \cite{Beneke:2018wjp} by some of the authors to off-shell kinematics and a larger set of Euclidean correlation functions.

In the continuum, the factorization of $T_{VW}^{\mu\nu}(p,q)$ in terms of the leading-twist $B$-meson LCDA, convoluted with a perturbative coefficient function, is well understood for large $E_{\gamma}=vp$ of order $m_b$ and small invariant mass $p^2 \ll m_b^2$. This has been established in analyses of four-lepton $B$-meson decays~\cite{Beneke:2021rjf,Bharucha:2021zay,Wang:2021yrr}. At leading order, the $B\to\gamma^*$ form factors for off-shell photons are proportional to the 
generalized $p^2$-dependent inverse moment of the $B$-LCDA,\footnote{Here $vp\equiv v\cdot p$ denotes $p^0$ in the $B$ rest frame and equals the photon energy $E_\gamma$ at $p^2=0$ for the correlation function of currents \eqref{eq:jVA}. We remark that the definition \eqref{eq:q2dependentinversemoment} differs from the definition given in~(3.12) of Ref.~\cite{Beneke:2021rjf} by a power correction, but both agree for $p^2\to 0$, which is the quantity of interest, see~\eqref{eq:lambdaB}.} 
\begin{align}
\label{eq:q2dependentinversemoment}
\lambda_B^{-1}(vp,p^2;\mu) = \int_0^\infty \! d\omega \,
\frac{\phiB(\omega;\mu)}{\omega - p^2/(2 vp)-i0^+} \,.
\end{align}
The prescription $p^2\to p^2+i0^+$ (and $vp>0$) is understood wherever it is not displayed explicitly in the following. Varying $p^2$ provides one with a handle on the contribution of small $\omega$ in the integral. To a certain extent, studying the $p^2$-dependence is a way to probe the shape of the LCDA instead of directly accessing the $\omega$-dependence. At $p^2=0$, the above $\lambda_B^{-1}(vp,p^2;\mu)$ coincides with $\lambda_B^{-1}(\mu)$ defined in \eqref{eq:lambdaB}. 

In this paper, we present a factorization analysis of the correlators $T^{\mu\nu}_{VW}(p,q)$ given in terms of the  electromagnetic and weak currents in~\eqref{eq:jVA} and $T_{PS}(p,q)$ with pseudoscalar and scalar currents as in~\eqref{eq:jSP}. More precisely, we calculate one-loop radiative corrections at leading power and subleading-power corrections at tree level to the Euclidean current correlation functions 
and study their sensitivity to $\lambda_B^{-1}$. The hard-collinear and soft power corrections are estimated following Ref.~\cite{Beneke:2018wjp}, and represent a central aspect of this work. We shall find that at non-zero $p^2$, or $vp > m_B/2$, power corrections in $1/m_B, 1/E_\gamma$ are suppressed without losing sensitivity to the parameter $\lambda_B$. Thus, the approach presented here provides a complementary method for the lattice determination of the $B$-meson LCDA $\phiB(\omega)$ via matching to QCD factorization.

The remainder of the article is organized as follows. In Sec.~\ref{sec:LO}, we analyze the correlation functions $T(p,q)$ at leading order and leading power to show that soft corrections can be suppressed at large energies $E_\gamma$ or non-vanishing off-shellness $p^2$. In Sec.~\ref{sec:corrections}, we then successively include radiative and higher-twist corrections, which modify the sensitivity of the correlators to the leading-twist LCDA $\phiB(\omega;\mu)$. A numerical analysis and prospects for the extraction of $\lambda_B$ from measuring these correlators are presented in Sec.~\ref{sec:results} before we conclude in Sec.~\ref{sec:conclusion}. Several appendices summarize analytic formulas and implementation details of the analysis. 

\section{Leading-power expressions and leading-order analysis}
\label{sec:LO}

\subsection{Basic definitions and leading-power expressions}

For $p^2>0$, the correlation function 
\begin{align}
    T^{\mu \nu}_{VW}(p,q) &= \int \! d^4 x \, e^{i p \cdot x} \bra{0} {\cal T} \left\{ j^\mu_{\rm em}(x), j^\nu_{\rm weak}(0) \right\} \ket{\bar{B}(p+q)} \notag \\ &=F_{A_\perp} g_\perp^{\mu\nu} v\cdot p +i F_V \varepsilon^{\mu \nu \alpha \beta}\, v_{\alpha} p_{\beta} - F_{A_\parallel} \,v^{\mu} p^{\nu} + (p^\mu,q^\nu) \text{ terms} \label{eq:FFdecomposition}
\end{align}
coincides with the hadronic tensor that defines the $B \to \gamma^*$ form factors for the four-lepton $B^- \to \ell \nu_\ell \ell \bar{\ell}$ decay amplitude.
Here the $(p^\mu,q^\nu)$ terms would vanish upon contraction with the leptonic tensor. We use the convention $\varepsilon^{0123}=1$.
In contrast to the on-shell photon case, the hadronic tensor at non-vanishing $p^2$ is decomposed into three form factors for massless leptons: $F_{A_\perp}$ and $F_V$ associated with the transverse polarization states, and one longitudinal form factor $F_{A_\parallel}$.\footnote{In the notation of Ref.~\cite{Beneke:2021rjf}, we work with the hatted form factors, because we do not consider the lepton-emission term. Technically speaking, the form factors are not invariant under electromagnetic gauge transformations, but this is of no concern when comparing to lattice {\em QCD} calculations.} 
In the following, we will only consider the two form factors $F_A \equiv F_{A_\perp}$ and $F_V$ that also contribute in  the on-shell photon limit.
Helicity conservation in high-energy QCD processes implies that the two form factors $F_V$ and $F_A$ are equal at leading power. Their left- and right-handed combinations are defined by
\begin{equation}
    F_{L} = \frac{1}{2} \left( F_V + F_A \right) \, , \qquad
    F_{R} = \frac{1}{2} \left( F_V - F_A \right) \, .
\end{equation}
The form factors depend on two independent kinematic Lorentz invariants, which we choose to be the invariant mass $p^2$ and the parameter $vp$ that coincides with the photon energy $E_\gamma$ in the on-shell limit. Introducing two light-like vectors $n_\pm^\mu = (1,0,0,\mp 1)$, with $n_-^2 = n_+^2 = 0$ and $n_+ n_- = 2$, we choose the spatial components of the momentum $p$ to point in the positive $z$ direction, such that its light-cone decomposition reads 
\begin{align}
 p^\mu = n_+ p \, \frac{n_-^\mu}{2} + n_- p \, \frac{n_+^\mu}{2} 
\,.
\end{align}
The invariants are then expressed as $p^2=(n_+p)(n_-p)$ and $vp =(n_+p+n_-p)/2$. From the perspective of soft-collinear effective theory (SCET), it would be natural to choose the variable $n_+ p$ instead of $vp$. However, to align our conventions with present lattice analyses we adopt $vp$. The two variables are related by 
\begin{equation}
    n_+p = vp +\sqrt{(vp)^2 -p^2} = 2vp - \frac{p^2}{2vp} + \mathcal{O}\bigg(\frac{\Lambda_{\rm QCD}^2}{m_b} \bigg) \; , 
\end{equation}
where the second term is a power correction for hard-collinear momenta $p^2 = (n_+p)(n_-p) \sim m_b \Lambda_{\rm QCD}$ and  $vp \sim n_+ p \sim m_b$.    

For $vp$ of order $m_b$, the correlation function is dominated by light-like distances between the two  currents at leading power in the $\Lambda_{\rm QCD}/vp$ expansion. Performing the light-cone expansion of the hard-collinear quark propagator that connects the two currents, only the leading-twist $B$-meson LCDA $\phiB(\omega)$ contributes, and, as a result, the left-handed form factor factorizes into 
\begin{align}
\label{eq:LPfactorization}
 F_L^{\rm LP}(vp,p^2)  &= 
e_u f_B m_B K^{-1}(\mu)\, C_V^{(A0)}(2vp,m_b;\mu) \int_0^\infty \! d\omega \, \phiB(\omega; \mu) \, \frac{J_V(2 vp\,\omega, p^2; \mu)}{2 vp\, \omega - p^2 - i 0^+} \nonumber \\
&\equiv \frac{e_u f_B m_B}{2 vp \,\lambda_B(vp,p^2;\mu)} \, R(vp,m_b,p^2;\mu)  \,,
\end{align}
where LP stands for leading power and $f_B$ is the QCD $B$-meson decay constant. The factor $K(\mu)$ is defined through the matching of $f_B$ to HQET,  see \eqref{eq:K}. $C_V^{(A0)} = 1 + \mathcal{O}(\alpha_s)$ and $J_V = 1 + \mathcal{O}(\alpha_s)$ are perturbative coefficient functions, whose first-order radiative corrections can be found in Appendix~\ref{sec:LPC}, \eqref{eq:CV} and~\eqref{eq:JV}. The factor $R(vp,m_b,p^2;\mu) = 1 + \mathcal{O}(\alpha_s)$ contains the higher-order radiative corrections from hard and hard-collinear loops.
We note that although the power counting $n_- p \sim \omega \sim \mathcal{O}(\Lambda_{\rm QCD})$ implies a hard-collinear photon momentum, the on-shell limit $p^2 \to 0$ is smooth, and the expression can be considered as an interpolation valid for hard-collinear and collinear external momentum. The right-handed helicity form factor $F_R$ is power suppressed relative to the left-handed $F_L$ and thus vanishes at leading power, $F_R^{\rm LP}=0$. 

For the (pseudo-)scalar currents, the correlation function and its form factor are defined by 
\begin{equation}
\label{eq:TP}
T_{PS}(p,q) = \int \! d^4 x \, e^{i p \cdot x} \bra{0} {\cal T} \left\{ j_5(x),\, j_{S}(0) \right\} \ket{\bar{B}(p+q)} = - vp \,F_P(vp,p^2) \, .  
\end{equation}
The LP factorization formula for the form factor retains the form of \eqref{eq:LPfactorization} with the hard matching coefficient and jet function $C_P^{(A0)}=1+\mathcal{O}(\alpha_s)$ and $J_P=1+\mathcal{O}(\alpha_s)$, replaced by their pseudoscalar counterparts given in~\eqref{eq:CP} and~\eqref{eq:JP}, respectively. At LP, we have
\begin{align}
\label{eq:FPfactorization} 
    F_P^{\rm LP}(vp,p^2) 
    &= 
    e_u f_B m_B K^{-1}(\mu)\,C_P^{(A0)}(2vp,m_b;\mu) \int_0^\infty \! d\omega \, \phiB(\omega; \mu) \, \frac{J_P(2 vp\, \omega, p^2; \mu)}{2vp\,\omega - p^2 - i 0^+}  \nonumber \\
    &\equiv \frac{e_u f_B m_B}{2 vp\, \lambda_B(vp,p^2;\mu)} \, R_P(vp,m_b,p^2;\mu) \,, 
\end{align}
with $R_P = 1 + \mathcal{O}(\alpha_s)$. Unlike the currents entering the correlator $T_{VW}^{\mu\nu}$, the scalar and pseudoscalar currents that define $T_{PS}$ require renormalization in QCD. The flavour-changing current $j_S$ is renormalized by loops with hard virtuality $m_b^2$. We renormalize it in the $\overline{\text{MS}}$ scheme and, unless explicitly stated, fix the QCD renormalization scale at $\nu=m_b$, writing $C_P^{(A0)}(2vp,m_b;\mu)\equiv C_P^{(A0)}(2vp,m_b;\nu=m_b,\mu)$. The flavour-diagonal pseudoscalar current $j_5$, on the other hand, 
connects to the spectator quark and is dressed by 
hard-collinear loops contained in the jet function $J_P$. We therefore identify its renormalization scale $\nu_5$ with the factorization scale $\mu$ of order $\sqrt{m_b\Lambda_{\rm QCD}}$, and write $J_P(2vp\,\omega,p^2;\mu)\equiv J_P(2vp\,\omega,p^2;\nu_5=\mu,\mu)$.

\subsection{Soft power corrections}
\label{subsec:softNLP}

For (hard-)collinear $p^2 \;\lessim \; m_b \Lambda_{\rm QCD}$ the correlators $T(p,q)$ are dominated by light-like separations of the currents at leading power.
Power corrections arise from two distinct mechanisms. The higher-twist hard-collinear contributions are well understood in the framework of soft-collinear factorization. To explain and demonstrate the main idea of this work, we consider in this subsection the soft corrections for the form factors $F_L$ and $F_P$ from large distances $x^2 \sim 1/\Lambda_{\rm QCD}^2$ between the two currents in \eqref{eq:T} at leading order (LO) in the strong coupling, i.e.~from $F_i^{\rm LP(LO)}(vp,p^2)$. Subsequent sections include one-loop radiative corrections and higher-twist corrections.
The soft corrections cannot be accessed in the standard light-cone expansion and are hence theoretically not on the same footing as the leading-power and hard-collinear corrections. The approach described below is a version of the technique known as light-cone sum rules (LCSR) \cite{Khodjamirian:1997tk,Agaev:2010aq,Braun:2012kp,Mikhailov:2016klg,Shifman:1978bx}. It is based
on the light-cone expansion and dispersion relations, relying on quark-hadron duality.

Power corrections to $T^{\mu \nu}_{VW}(p,q)$ are classified into helicity-preserving and helicity-violating terms in the $F_{L,R}$ basis. We adopt their decomposition and notation from Ref.~\cite{Beneke:2018wjp}. 
We thus decompose the form factors relevant to $T^{\mu \nu}_{VW}(p,q)$ and $T_{PS}(p,q)$ as 
\begin{align}
    F_L(vp,p^2) &= F_L^{\rm LP}(vp,p^2) + \xi(vp,p^2) \,, \nonumber \\  
    F_R(vp,p^2)&= \Delta\xi(vp,p^2) \,, \nonumber \\ 
    F_P(vp,p^2)&= F_P^{\rm LP}(vp,p^2) + \xi_P(vp,p^2) \, , \label{eq:FF}
\end{align}
where $\xi$, $\Delta\xi$ and $\xi_P$ include hard-collinear and soft power corrections.

The dispersive approach to estimating soft contributions based on the QCDF expressions assumes that the form factors $F_{L,R}$ for fixed $vp$ fulfill an unsubtracted dispersion relation, and leads to a sum rule, which is improved by Borel transformation. We omit the details of the derivation as it follows the same steps as in Ref.~\cite{Beneke:2018wjp} except that $p^2$ is not set to 0, resulting in 
\begin{align}
    \xi^{\rm soft}_{i}(vp,p^2) = \frac{1}{\pi} &\int_{0}^{s_0}\!\frac{ds}{s-p^2}\,
\Big[ \frac{s-p^2}{m_\rho^2-p^2}e^{-(s -m^2_\rho)/M^2} - 1 \Big]\, \mathrm{Im} \,F^{\rm QCDF}_{i}(vp,s) \; , \quad i=L,R\; ,\label{eq:xi-soft-VA} 
\end{align}
where $m_\rho$ is the $\rho$-meson mass, $s_0$ the continuum threshold above which quark-hadron duality is assumed to hold, and $M$ the Borel parameter. The soft correction is computed from the discontinuity of the QCDF result, which in general (but not in this subsection) also includes the hard-collinear higher-twist terms. For the correlation function $T_{PS}$ of pseudoscalar-scalar currents the derivation of the soft contribution is identical. However, the mass of the lowest-lying pseudoscalar state, the pion, is very small and vanishes in the chiral limit. In this limit, the correlation function diverges at $p^2\to 0$ and it is necessary to keep $
-p^2\gg m_\pi^2$ finite. The expression 
\begin{align}
 \xi^{\rm soft}_P(vp,p^2) &= 
\frac{1}{\pi}\int_{0}^{s_{0,P}}\!\frac{ds}{s-p^2}\,
\Big[ \frac{s-p^2}{m_\pi^2-p^2}e^{-(s-m^2_\pi)/M_P^2} - 1 \Big]\, 
\mathrm{Im} \,F^{\rm QCDF}_P(vp,s) \; , \label{eq:xi-soft-P} 
\end{align}
for the soft power correction 
differs from \eqref{eq:xi-soft-VA} only in the meson mass and the parameters $s_{0,P}$ and $M_P$. We determine the latter two from a sum rule for the decay constant $f_\pi$ in Appendix~\ref{app:SPsumrule}.

In the following, we aim to suppress the soft contribution by choosing suitable values for $p^2$ and $vp$. We choose hard-collinear Euclidean virtuality $-p^2 \;\lessim\; \mathcal{O}(m_b\Lambda_{\rm QCD})$  and note that lattice simulations \cite{Giusti:2025ibe} currently achieve $-p^2\sim 0.7~{\rm GeV}^2$, while 
larger values should not pose difficulties. However, for $-p^2$ larger than the hard-collinear scale the $\omega$-dependence in the first line of~\eqref{eq:LPfactorization} is screened. The leading term can then be expressed (approximately) in terms of the $B$-meson decay constant, and the correlation function loses its sensitivity to $\phi_+(\omega;\mu)$. In addition to $-p^2$, below we also vary the parameter $vp$ in the range of $1.5-5.0~{\rm GeV}$, which includes an unphysical region where $vp >m_B/2$ that can, however, be probed on the lattice~\cite{Giusti:2025ibe}. 

\subsection{The left-handed form factor \texorpdfstring{$F_L$}{FL}}

We show the size of the soft correction \eqref{eq:xi-soft-VA} for the helicity form factor $F_L$ 
at leading-order (LO) accuracy  in $\alpha_s$, at which order all matching coefficients ($C_V^{(A0)}$, $J_V$, $K$ in \eqref{eq:LPfactorization}) can be set to unity.
The discontinuity of the QCDF expression \eqref{eq:LPfactorization} is then proportional to 
$\phiB$ itself, and \eqref{eq:xi-soft-VA} gives 
\begin{align}
    \xi^{\rm soft(LO)}_{L,\rm tw2} = \frac{e_u f_B m_B}{2vp}\int_{0}^{s_0}\!\frac{ds}{s-p^2}\,
\Big[ \frac{s-p^2}{m_\rho^2-p^2}e^{-(s-m^2_\rho)/M^2}  - 1 \Big] \, \phiB\bigg( \frac{s}{2vp};\mu\bigg)\, . 
\label{eq:xi-soft-VA-LO}
\end{align}
Since $F_R$ vanishes at LP, one finds $\Delta\xi^{\rm soft(LO)}_{\rm tw2}(vp,p^2)=0$. Taking $p^2\to 0$ in \eqref{eq:xi-soft-VA-LO}, one recovers the expressions in Ref.~\cite{Beneke:2018wjp}. 
We define 
\begin{align}
    \widehat{\xi}_{i,\rm tw2}^{\rm soft(LO)}(vp,p^2) \equiv \frac{\xi_{i,\rm tw2}^{\rm soft(LO)}(vp,p^2)}{F_i^{\rm LP(LO)}(vp,p^2)} \; , \qquad i=L,P \,,\label{eq:xi-hat-vector}
\end{align}
since we are interested in the size of the soft correction relative to the LP result.

\begin{figure}
    \centering
    \includegraphics[width=0.7\linewidth]{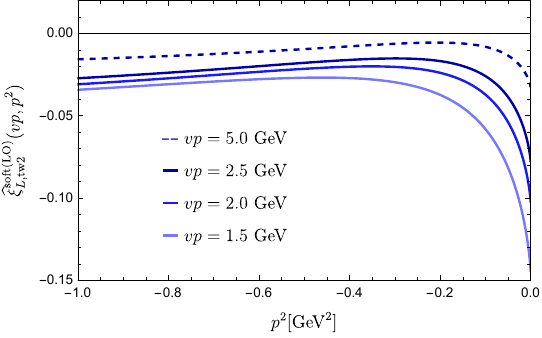}
    \caption{Normalized soft contribution $\widehat{\xi}^{\rm soft(LO)}_{L,\rm tw2}$ 
     evaluated at LO in the strong coupling, shown for Euclidean $p^2<0$. The solid blue curves are drawn for $vp =1.5, 2.0, 2.5\,{\rm GeV}$ (from bottom to top). The dashed blue line depicts the case of $vp = 5.0\,{\rm GeV} > m_B/2$. The sum-rule parameters are $s_0=1.5\,{\rm GeV}^2$ and $M^2=1.25\,{\rm GeV}^2$, $\lambda_B=0.35~{\rm GeV}$.}
    \label{fig:vectorLPLO}
\end{figure}

To evaluate this expression numerically, we adopt the exponential model 
\begin{align}
    \phiB(\omega;\mu) = \frac{\omega}{\lambda_B^2} \,e^{-\omega/\lambda_B} \; , \label{eq:expmodel}
\end{align}
and fix $\lambda_B=0.35~{\rm GeV}$. The numerical values of all masses and parameters are listed in Tab.~\ref{table:parameters} in Appendix~\ref{app:inputs}.

In Fig.~\ref{fig:vectorLPLO}, we depict the dependence of the relative LO soft contribution on the virtuality $p^2$ for different values of $vp$, including the unphysical value $vp = 5.0$ GeV, which is accessible on the lattice. We observe that both non-vanishing space-like $p^2$ and larger values of $vp$ suppress the soft correction. For fixed $vp$, its magnitude reaches a minimum in the interval $p^2 \in [-0.5, -0.2]$ GeV$^2$, where the maximal size of the soft corrections is only about $4\%$. In contrast, at $p^2=0$, the slope of the curve becomes infinite, and the soft correction reaches up to about $15\%$ of the LP result. For large negative values of $p^2$, the correction approaches a constant value. 

\begin{figure}[t]
\centering
    \includegraphics[width=0.7\linewidth]{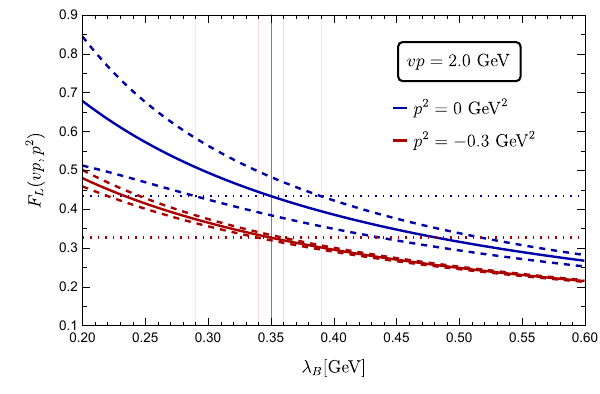}\par
    \includegraphics[width=0.7\linewidth]{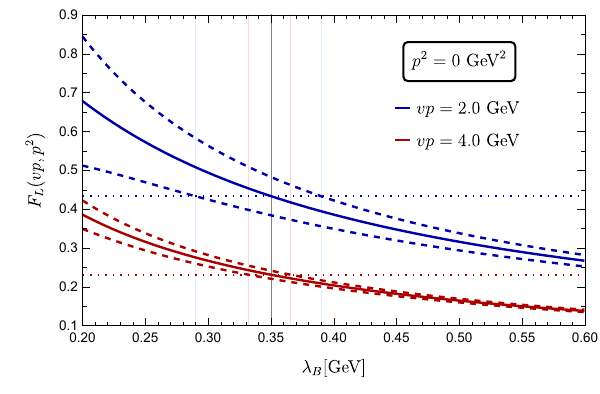}\par
    \caption{Projected sensitivity to $\lambda_B$ centered around the value $\lambda_B=0.35~{\rm GeV}$. The form factor $F_L$ contains the LP factorization result \eqref{eq:LPfactorization} and the soft twist-2 contribution \eqref{eq:xi-soft-VA-LO} at LO accuracy. We compute the error bands from the absolute value of the soft correction $\xi^{\rm soft(LO)}_{L,\rm tw2}$ in \eqref{eq:xi-soft-VA-LO}. The faint vertical lines project the uncertainty on $\lambda_B$ from \eqref{eq:xi-soft-VA-LO} centered around the assumed true value of $\lambda_B$.}
    \label{fig:lamBLO}
\end{figure}

The suppression of the soft correction by suitable choices of $vp$ and $p^2$ is one of our main motivations for studying the sensitivity of the correlation functions~\eqref{eq:T} to $\phiB(\omega;\mu)$. We display the sensitivity to the inverse moment $\lambda_B$ for selected benchmark values in Fig.~\ref{fig:lamBLO}. In particular, we compare different choices of $(vp,p^2)$, and the projected uncertainty when converting a (lattice pseudo-)measurement of the form factor $F_L$ into a $\lambda_B$ determination. 
We show the sum of the LP factorization result and the soft correction as the central curves, and treat the soft correction as an estimate of the uncertainty on this result (dashed lines). To quantify the sensitivity to $\lambda_B$, we assume a true value of $\lambda_B=0.35~{\rm GeV}$. The vertical red and blue lines then indicate the projected uncertainty on $\lambda_B$ from an ideal (pseudo-)measurement of the correlation function, or equivalently of $F_L$. 

Adapting $vp$ and $p^2$ significantly reduces the $\lambda_B$ uncertainty compared to the physical on-shell case, which follows from the suppression of the soft contribution. For example, for $vp = 2.0$ GeV, the width of the window shrinks by about a factor of five, from approximately $30\%$ uncertainty to about $6\%$ at a virtuality of $p^2=-0.3~{\rm GeV}^2$ (upper panel of Fig.~\ref{fig:lamBLO}). Similarly, for fixed $p^2=0$, the window still shrinks by about a factor of three, to an uncertainty of about $10\%$ on $\lambda_B$ when raising $vp$ from $2.0$ GeV to $4.0$ GeV (lower panel of Fig.~\ref{fig:lamBLO}). We note that Ref.~\cite{Bharucha:2026bwx} also finds a suppression of the soft contribution at non-vanishing space-like $p^2$, but considers a larger value $-p^2=2~{\rm GeV}^2$, at which the sensitivity of the form factor to $\lambda_B$ is reduced. 
The above findings from the LO treatment motivate the detailed analysis including radiative and power corrections in Sec.~\ref{sec:corrections} and Sec.~\ref{sec:results}.

\subsection{The form factor \texorpdfstring{$F_P$}{FP}}
\label{subsec:pseudoscalar}

\begin{figure}
    \centering
    \includegraphics[width=0.7\linewidth]{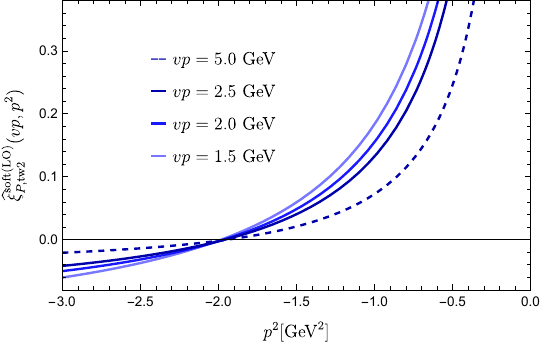}
    \caption{Normalized soft contribution $\widehat{\xi}^{\rm soft(LO)}_{P,\rm tw2}$  to the pseudoscalar form factor 
    at LO accuracy for $p^2<0$ and $vp=1.5,\ 2.0,\ 2.5,\ 5.0~{\rm GeV}$ (from left to right in the upper right region). The threshold and the Borel parameters are $s_{0,P}=1.75~{\rm GeV}^2$ and $M_P^2 = 2.5~{\rm GeV}^2$, respectively. $\lambda_B=0.35~{\rm GeV}$.}
    \label{fig:scalarLPLO}
\end{figure}

For the correlation function $T_{PS}$ of (pseudo-)scalar currents we apply the same strategy as in the previous subsection. The main differences arise from the light pion mass $m_\pi$ and the different sum-rule parameters $s_{0,P}$ and $M_P$ in the soft contribution. Based on the LP result \eqref{eq:FPfactorization}, we find at LO  
\begin{align}
    \xi^{\rm soft (LO)}_{P,\rm tw2} = \frac{e_u f_B m_B}{2vp}\int_{0}^{s_{0,P}}\!\frac{ds}{s-p^2}\,
\Big[ \frac{s-p^2}{m_\pi^2-p^2}e^{-(s-m^2_\pi)/M_P^2}  - 1 \Big] \, \phiB\bigg( \frac{s}{2vp};\mu\bigg) \, .
\label{eq:xi-soft-SP-LO}
\end{align}
In Appendix~\ref{app:SPsumrule}, we motivate the values $s_{0,P}=1.75\,{\rm GeV}^2$ and $M_P^2=2.5~{\rm GeV}^2$ from a sum rule for the pion decay constant $f_\pi$. We depict the dependence of the normalized soft correction $\widehat{\xi}^{\rm soft(LO)}_{P,\rm tw2}(vp,p^2)$ on the virtuality $p^2$ in Fig.~\ref{fig:scalarLPLO} for the same values of $vp$ as for $F_L$. 

Fig.~\ref{fig:scalarLPLO} reveals a qualitative difference in the behaviour of the soft correction compared to the $T^{\mu\nu}_{VW}$ correlation function. The soft contribution monotonically decreases with increasing $-p^2$, eventually approaching a constant value. In the limit $p^2\to 0$, the soft contribution exceeds the LP result due to the small value of the pion mass in the denominator of \eqref{eq:xi-soft-SP-LO}. The origin of this effect is the small mass of the pion, which is the Goldstone boson of chiral symmetry breaking. (In the chiral limit, this correlation function diverges at $p^2=0$.) Neglecting $\mathcal{O}(\alpha_s)$ corrections, the soft contribution to the pseudoscalar form factor at $p^2=0$ is given by 
\begin{align}
    \xi^{\rm soft(LO)}_{P,\rm tw2}(vp,p^2=0) &= \frac{e_u f_B m_B}{2vp} \int_0^{s_{0,P}} ds \bigg[ \frac{e^{-(s-m_\pi^2)/M_P^2}}{m_\pi^2}-\frac{1}{s} \bigg] \,\phiB\bigg(\frac{s}{2vp};\mu\bigg) \; . \label{eq:xiPsoft0}
\end{align}

We employ our results for the form factors in the kinematic region where the soft contributions are suppressed relative to the LP hard and hard-collinear terms. Simultaneously, we want $-p^2$ to be as close to zero as possible and in a realistic range for  lattice calculations. To this end, for the pseudoscalar form factor, we consider the range of $p^2$ around $-0.7~{\rm GeV}^2$ for which the relative size of the soft correction is about $20\%-30\%$. In the future,  lattice calculations may be able to achieve larger negative $p^2$, such that the $p^2$-dependence of the soft correction can be better constrained. At present, the pseudoscalar channel does not add sensitivity to the $B$-meson LCDA. Nevertheless, the variety of correlation functions~\eqref{eq:T} provides an independent check of the dispersive treatment of the soft contribution by comparing against lattice simulations, cf.~Ref.~\cite{Bali:2018spj} for light-quark correlation functions. 


\section{Radiative and power corrections}
\label{sec:corrections}

We next include one-loop corrections to the LP expressions for the form factors and the associated soft power correction through the dispersive treatment. 
Together with the hard-collinear $\Lambda_{\rm QCD}/vp$ and $\Lambda_{\rm QCD}/m_b$ power corrections of higher twist and their induced soft corrections, we extend the corresponding results in Ref.~\cite{Beneke:2018wjp} to $p^2\not=0$. We give an overview of these corrections in this section. 
To this end, we decompose the power-suppressed contributions to the form factors defined in \eqref{eq:FF} into 
\begin{align}
\xi(vp,p^2) &=  \xi^{\rm ht}(vp,p^2) + \big[ \xi^{\rm soft}_{\rm tw2}  + \xi_{\rm tw34}^{\rm soft} + \xi_{\rm tw56}^{\rm soft} \big](vp,p^2)\, , \notag \\
\Delta \xi(vp,p^2) &= \Delta\xi^{\rm ht}(vp,p^2) +  \big[ \Delta\xi_{\rm tw34}^{\rm soft} + \Delta\xi_{\rm tw56}^{\rm soft} \big](vp,p^2)\, , \notag \\
\xi_P(vp,p^2) &= \xi_P^{\rm ht}(vp,p^2) + \big[\xi_{P,\rm tw2}^{\rm soft} + \xi_{P,\rm tw34}^{\rm soft} + \xi_{P,\rm tw56}^{\rm soft} \big](vp,p^2)\, . \label{eq:powercorrections}
\end{align}
We label the hard-collinear higher-twist terms 
by ``ht'' and the soft effects from long distances $x^2 \sim 1/\Lambda_{\rm QCD}^2$ captured by the sum rule method with ``soft''. 

The hard-collinear corrections are organized by a hierarchy of operators of increasing collinear twist in the light-cone expansion and receive contributions up to twist-3,4 at next-to-leading power, contained in $\xi^{\rm ht}$, $\Delta\xi^{\rm ht}$ and $\xi^{\rm ht}_P$. For the left-handed and the scalar form factor, $\xi^{\rm ht}$ and $\xi^{\rm ht}_P$ correspond to a power correction to the LP factorization while for the right-handed form factor $\Delta\xi^{\rm ht}$ is the leading term in the twist  expansion. The soft corrections obtained by the light-cone sum rule generally receive contributions from operators of all possible twists at a given power in $1/vp$ and $1/m_b$ as they do not follow the hierarchy of the twist expansion. This in principle requires the calculation of an infinite number of terms to obtain the full result, but one expects operators with increasing twist (dimension) to be suppressed by inverse powers of the threshold and Borel parameters $s_0,M^2 \gg \Lambda_{\rm QCD}^2$. We include the soft terms up to twist-3,4 through the dispersive treatment of the hard-collinear higher-twist contributions to 
$F_i^{\rm QCDF}$. 
To estimate the numerical size of soft effects beyond twist-4, we calculate contributions of twist-5,6 in a factorization approximation. In the numerical evaluation, we treat the latter as an intrinsic uncertainty of the truncation of the series of next-to-leading power soft corrections. 

We derive each term in \eqref{eq:powercorrections} by strictly following the procedure and notation of Ref.~\cite{Beneke:2018wjp}, except that we do not use the equation of motion for the higher-twist LCDAs when presenting the explicit formulas for the radiative, higher-twist and soft corrections in Appendix~\ref{sec:app:NLP}.

\subsection{Radiative corrections}
\label{subsec:radiativecorrections}

In the LP factorization formulas \eqref{eq:LPfactorization} and~\eqref{eq:FPfactorization}, the radiative corrections are encoded in the factors $R(vp,m_b,p^2;\mu)$ and $R_P(vp,m_b,p^2;\mu)$ as well as in the scale evolution of the leading-twist LCDA $\phiB(\omega;\mu)$. These factors are built from the hard matching coefficients of the SCET operators, the hard-collinear jet functions and the matching coefficient of the $B$-meson decay constant in the static limit. For all of them, we include short-distance $\mathcal{O}(\alpha_s)$ corrections from the hard scale $\mu_h^2 \sim m_b^2$ and hard-collinear scale $\mu^2 \sim m_b \Lambda_{\rm QCD}$. The respective expressions for the hard matching coefficients $C_V^{(A0)}$ and $C_P^{(A0)}$ are given in~\eqref{eq:CV} and~\eqref{eq:CP} of Appendix~\ref{sec:LPC}, and those for the jet functions $J_V$ and $J_P$ in~\eqref{eq:JV} and~\eqref{eq:JP}. The matching relation between the $B$-meson decay constant $f_B$ in QCD and its static limit $F_B(\mu)$ is~\eqref{eq:K}. 

We evolve the hard coefficients from the hard scale and $\phiB(\omega;\mu)$ from the soft scale to a common hard-collinear factorization scale $\mu^2 \sim m_b \Lambda_{\rm QCD}$ with next-to-next-to-leading logarithmic (NNLL) accuracy using their two-loop anomalous dimensions and the three-loop cusp anomalous dimension. We solve the non-local evolution equation of the $B$-meson LCDA numerically via discretization based on the evolution equations in Refs.~\cite{Braun:2019wyx,Galda:2020epp}. Numerically, we achieve sub-percent precision. Further details on the anomalous dimensions, evolution factors and implementation can be found in the appendices.
Throughout, we evolve the strong coupling with three-loop precision and $n_f=4$ active flavours. We do not evolve the higher-twist LCDAs, which appear only in tree-level expressions, and the same applies to the leading-twist LCDA $\phiB(\omega)$ whenever it contributes to these expressions.

\subsection{Higher-twist corrections}
\label{subsec:highertwistcorrections}

Following the analysis of Ref.~\cite{Beneke:2018wjp}, we calculate the higher-twist terms from an expansion of the hard-collinear quark propagator in a soft gluon background \cite{Balitsky:1987bk}. The corrections obtained in this way are suppressed by one power of the large parameter $vp$. In addition, power corrections in $1/m_b$ arise from the $b$-quark contribution to the current $j$ in~\eqref{eq:T}, from matching to the HQET decay constant as well as from the equations of motion for the HQET field $h_v$. We include them in the higher-twist corrections and write
\begin{align}
\label{eq:xihtsplit}
    \xi^{\rm ht} (vp,p^2) &= \xi^{1/vp}(vp,p^2) + \xi^{1/m_b}(vp,p^2) \, ,\nonumber \\
    \Delta\xi^{\rm ht}(vp,p^2) &= \Delta\xi^{1/vp}(vp,p^2) + \Delta\xi^{1/m_b}(vp,p^2) \, ,\nonumber \\
    \xi_P^{\rm ht} (vp,p^2) &= \xi_P^{1/vp}(vp,p^2) + \xi_P^{1/m_b}(vp,p^2) \,.
\end{align}
The individual contributions, expressed in terms of convolution integrals involving $B$-LCDAs up to twist-4, can be found in~\eqref{eq:xiht} and~\eqref{eq:xiPht} of Appendix~\ref{sec:app:NLP}. We note that both the $1/vp$ and $1/m_b$ corrections give rise to additional soft contributions in the sum rule approach presented in Sec.~\ref{subsec:softNLP}. To parametrize the higher-twist LCDAs, we use a joint model ansatz parametrized by a single profile function as in Ref.~\cite{Beneke:2018wjp} and summarized in  Appendix~\ref{app:HT}. 

The hard-collinear terms $\xi^{\rm ht}$, $\Delta\xi^{\rm ht}$ and $\xi_P^{\rm ht}$ calculated through the light-cone expansion of the light-quark propagator exactly correspond to the ones we obtain in the standard QCDF approach at short distances $x^2 \sim 1/(\Lambda_{\rm QCD} m_b)$ using SCET. The virtuality $p^2$ in the resulting integrals acts as a regulator such that all convolutions are endpoint finite \cite{Beneke:2018wjp,Beneke:2021rjf}. For $p^2=0$, the integrals become finite after using the EOM relations between the higher-twist LCDAs. A priori, this seems to be a coincidence that remains to be understood in the framework of a fundamental factorization theorem at NLP. Numerically, we find that the size of the hard-collinear term $\xi^{\rm ht}$ is about $(20-25)\%$ relative to $F_L^{\rm LP}$, while the sizes of $\Delta\xi^{\rm ht}$ and $\xi_P^{\rm ht}$ are roughly $10\%$ relative to $F_L^{\rm LP}$ and $F_P^{\rm LP}$, respectively. 

\subsection{Soft corrections}
\label{subsec:softcorrections}

We estimate the long-distance soft corrections  based on the discontinuities of the QCDF form factors according to~\eqref{eq:xi-soft-VA} and~\eqref{eq:xi-soft-P}. Including the hard-collinear power corrections discussed above, the QCDF form factors read
\begin{align}
    F_L^{\rm QCDF}(vp,p^2) &= F_L^{\rm LP}(vp,p^2) + \xi^{\rm ht}(vp,p^2) \, , \notag \\
    F_R^{\rm QCDF}(vp,p^2) &= \Delta \xi^{\rm ht}(vp,p^2) \, , \notag \\
    F_P^{\rm QCDF}(vp,p^2) &= F_P^{\rm LP}(vp,p^2) + \xi_P^{\rm ht}(vp,p^2) \, . \label{eq:FQCDF}
\end{align}
The addition of one-loop radiative corrections to $F_L^{\rm LP}$ and $F_P^{\rm LP}$ also affects the expressions for $\xi^{\rm soft}_{\rm tw2}$ and $\xi^{\rm soft}_{P,\rm tw2}$ given in \eqref{eq:xisoftLP} and \eqref{eq:xiPsoftLP}. At the one-loop order the discontinuities of the leading-power expressions involve the effective functions $\phi^{\rm eff}(\omega;\mu)$ and $\phi_P^{\rm eff}(\omega;\mu)$ given in~\eqref{eq:phiPeff} and~\eqref{eq:phieff}, which contain convolution integrals over $\phiB(\omega;\mu)$. The twist-3,4 results $\xi_{\rm tw34}^{\rm soft}$, $\Delta\xi_{\rm tw34}^{\rm soft}$ and $\xi_{P,\rm tw34}^{\rm soft}$ arising from the power-suppressed hard-collinear terms in~\eqref{eq:FQCDF} are presented separately for the $1/vp$- and $1/m_b$-suppressed terms in~\eqref{eq:xisoft34} to~\eqref{eq:XiS}.

As already mentioned, soft corrections involve contributions from all orders of the light-cone (twist) expansion. In the light-cone sum rule, terms of higher twist are expected to be suppressed by inverse powers of the continuum threshold and Borel parameter $s_0,M^2 \gg \Lambda_{\rm QCD}^2$ to compensate for their increasing operator dimension. The power counting is, however, non-trivial. As an example, the higher-twist contributions in Sec.~\ref{subsec:highertwistcorrections} lead to soft corrections which are formally suppressed by additional powers of $1/vp$ since the integration is restricted to $\omega \leq s_0/(2vp)$. In Ref.~\cite{Beneke:2018wjp}, these terms were retained and found to be numerically significant due to the relatively large threshold parameter $s_0/(vp\,\Lambda_{\rm QCD}) \gg \Lambda_{\rm QCD}/(vp)$. 

The additional suppression does not necessarily apply to soft contributions of higher twist, in particular beyond twist-4. To estimate the size of such corrections, we calculate the contributions of twist-5,6 using a factorization approximation \cite{Agaev:2010aq,Beneke:2018wjp}. The higher-twist four-particle LCDAs are factorized into products of the quark condensate and two-particle LCDAs. After applying the dispersive treatment presented in Appendix~\ref{app:LCSR}, some terms in the soft corrections contribute at the same power as the hard-collinear twist-3,4 corrections. We present the twist-5,6 terms $\xi^{\rm soft}_{\rm tw56}$, $\Delta \xi^{\rm soft}_{\rm tw56}$ and $\xi_{P,\rm tw56}^{\rm soft}$ in \eqref{eq:xisoft56} with details of the derivation in the preceding equations. Since the factorization approximation corresponds to a rough estimate, we treat the twist-5,6 terms obtained by this method as an intrinsic uncertainty of the approach. 

\begin{figure}[t]
    \centering
    \includegraphics[width=0.7\linewidth]{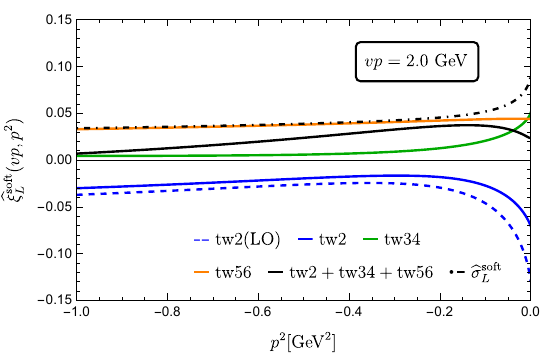} \par \vspace*{0.2cm}
    \includegraphics[width=0.7\linewidth]{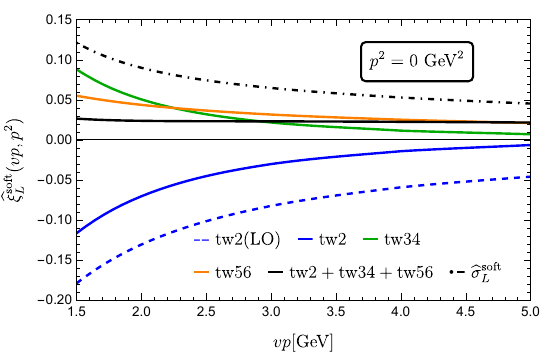} \par
    \caption{Normalized soft corrections $\widehat{\xi}_L^{\rm soft}\equiv\xi^{\rm soft}_L/F_L^{\rm LP}$ for the individual contributions defined in \eqref{eq:xisoftLP}, \eqref{eq:xisoft34} and \eqref{eq:xisoft56}. The dashed blue line represents the LO result \eqref{eq:xi-soft-VA-LO}. The normalized error estimate  $\widehat{\sigma}^{\rm soft}_L$ is calculated from \eqref{eq:sigmaL}. $\lambda_B=0.35~{\rm GeV}$.}
    \label{fig:softplots}
\end{figure} 

To illustrate the size of the soft corrections, we numerically evaluate the soft contributions to the left-handed form factor $F_L$, varying $p^2$ at fixed $vp$ and $vp$ at fixed $p^2$. Following the analysis in Sec.~\ref{sec:LO}, in the remainder of this subsection we investigate whether these corrections can be suppressed by choosing $p^2<0$ or increasing $vp$. The right-handed and pseudoscalar form factors $F_R$ and $F_P$ primarily serve as independent control channels. We discuss them separately in Sec.~\ref{sec:results}.

We adopt the exponential model \eqref{eq:expmodel} as an input at the soft scale $\mu_0=1~{\rm GeV}$ and fix the value $\lambda_B(\mu_0)=0.35~{\rm GeV}$.
We choose the hard scale $\mu_h=m_b$ and evolve the hard matching coefficients and $K^{-1}$ from $\mu_h$, and the leading-twist $B$-meson LCDA from $\mu_0$, to the common hard-collinear factorization scale $\mu=1.5~{\rm GeV}$ with NNLL accuracy. For benchmark comparisons, we present numerical values for the solution of the two-loop RGE of $\phi_+(\omega;\mu)$ in Appendix~\ref{app:sec:BLCDA_evolution}, Tab.~\ref{tab:phiplus_evolution}. The jet functions are evaluated at the hard-collinear scale and do not require evolution. The remaining numerical input parameters are summarized in Appendix~\ref{app:inputs}, Tab.~\ref{table:parameters}.
We normalize the individual soft corrections to the LP factorization result, defining $\widehat{\xi}_{L,i}^{\rm soft}\equiv\xi_{L,i}^{\rm soft}/F_L^{\rm LP}$ for $i=\mathrm{tw2},\mathrm{tw34},\mathrm{tw56}$. The denominator $F_L^{\rm LP}$ now includes the one-loop radiative corrections and NNLL resummation discussed above.

Fig.~\ref{fig:softplots} shows the various soft corrections as functions of $p^2$ and $vp$ in the upper and lower panels, respectively. Across the entire $p^2$ range, the soft corrections are generally small and remain below $10\%$ of the LP result in magnitude. The radiative corrections reduce the soft twist-2 contribution, in particular at $p^2=0$, where the total difference between LO and NLO amounts to roughly $7\%$ of $F_L^{\rm LP}$. The soft twist-3,4 terms rapidly decrease for larger negative $p^2$, reaching values below $1\%$ over the plotted range. On the other hand, the soft twist-5,6 terms vary only mildly, staying at around $4\%$ over the depicted range of $p^2<0$. The lower panel of Fig.~\ref{fig:softplots} shows that, at $p^2=0~\mathrm{GeV}^2$, increasing $vp$ reduces all soft contributions relative to $F_L^{\rm LP}$. It is worth noting that the soft contributions associated with the twist-2 and twist-3,4 QCDF terms have opposite signs and largely cancel. Their sum amounts to less than $1\%$ of $F_L^{\rm LP}$ at $p^2=-0.3~\mathrm{GeV}^2$ and $vp=2~\mathrm{GeV}$.

In order to quantify how the reduction of the soft correction with increasing $-p^2$ and $vp$ benefits the determination of $\lambda_B$, we assign an uncertainty to the soft contribution by summing in quadrature the last computed term at every twist order, that is, we define
\begin{align}
    \sigma^{\rm soft}_i = \sqrt{ \big|\xi_{i,\rm tw2}^{\rm soft}-\xi_{i,\rm tw2}^{\rm soft(LO)}\big|^2 + \big| \xi_{i,\rm tw34}^{\rm soft} \big|^2 + \big| \xi_{i,\rm tw56}^{\rm soft} \big|^2 } \; , \quad i=L,R,P  \label{eq:sigmaL}
\end{align}
for all form factors. (For the right-handed form factor, 
$\xi_i^{\rm soft}$ means $\Delta\xi^{\rm soft}$.) In other words, we assign a conservative 100\% uncertainty (i.e., $\pm \sigma^{\rm soft}_i$) to the one-loop soft twist-2 term and separately to the entire soft twist-3,4 and twist-5,6 terms.  The normalized uncertainty $\sigma_L^{\rm soft}/F_L^{\rm LP}$ is shown as the dash-dotted black curve in Fig.~\ref{fig:softplots}. Over the plotted ranges, it decreases monotonically with increasing $-p^2$ and $vp$. Near $p^2=0$, the three terms entering the uncertainty are of comparable size, whereas the soft twist-5,6 contribution dominates at larger $-p^2$.

Including the one-loop twist-2, the twist-3,4 and the twist-5,6 soft contributions qualitatively changes the behaviour of the soft effects compared to the LO analysis in Sec.~\ref{sec:LO}, but does not change the main observation: their (normalized) size and uncertainty decrease with increasing $-p^2$ and $vp$ in the physically interesting ranges. Suitable choices of $vp$ and $p^2$ should therefore improve the projected sensitivity to $\lambda_B$ by reducing the uncertainty associated with soft corrections, motivating further lattice studies of the correlation functions. 


\section{Form factors}
\label{sec:results}

We now present numerical results for the three form factors $F_L$, $F_R$ and $F_P$ that parametrize the correlation functions $T^{\mu \nu}_{VW}$ and $T_{PS}$. We focus primarily on $F_L$, which provides the most precise probe of the leading-twist LCDA $\phiB(\omega;\mu)$, whereas $F_R$ and $F_P$ rather serve as control channels. Below, we discuss in particular how radiative and power corrections affect the sensitivity to $\lambda_B$ compared to the LO analysis shown in Fig.~\ref{fig:lamBLO}. 

The complete decomposition of the form factors in terms of the LP factorization term, higher-twist hard-collinear corrections and soft corrections up to twist-5,6 reads 
\begin{align}
    F_L(vp,p^2) &= F_L^{\rm LP}(vp,p^2) + \xi^{\rm ht}(vp,p^2) + \big[ \xi^{\rm soft}_{\rm tw2} + \xi^{\rm soft}_{\rm tw34}+ \xi^{\rm soft}_{\rm tw56} \big](vp,p^2)  \; , \notag \\ 
    F_R(vp,p^2) &= \Delta\xi^{\rm ht}(vp,p^2) + \big[ \Delta \xi^{\rm soft}_{\rm tw34}+ \Delta\xi^{\rm soft}_{\rm tw56} \big](vp,p^2)\; , \notag \\ 
    F_P(vp,p^2) &= F_P^{\rm LP}(vp,p^2) + \xi_P^{\rm ht}(vp,p^2) + \big[\xi^{\rm soft}_{P,\rm tw2} + \xi^{\rm soft}_{P,\rm tw34} + \xi^{\rm soft}_{P,\rm tw56} \big](vp,p^2) \; . \label{eq:FFcomplete}
\end{align}
Our main goal is to assess how soft corrections, which are the theoretically least controlled contributions, affect the determination of $\lambda_B$. We therefore keep fixed the remaining input parameters and perturbative scales, including the $B$-LCDA models (on which the soft contribution also depends), and leave a comprehensive uncertainty analysis along the lines of Ref.~\cite{Beneke:2018wjp}
for future work. Details about the implementation 
and numerical evaluation of the various terms in \eqref{eq:FFcomplete} have been given below 
\eqref{eq:FPfactorization} and in Secs.~\ref{subsec:radiativecorrections} and~\ref{subsec:softcorrections}, see also Appendices~\ref{app:parameters}--\ref{app:HT}.  

\subsection{The form factor \texorpdfstring{$F_L$}{FL} and sensitivity to \texorpdfstring{$\lambda_B$}{lambdaB}}
\label{subsec:FLNLP} 

\begin{figure}[t]
    \centering
    \noindent \includegraphics[width=0.7\linewidth]{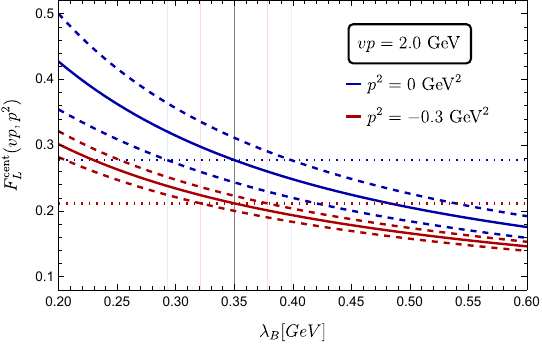} \par \vspace*{0.4cm} \includegraphics[width=0.7\linewidth]{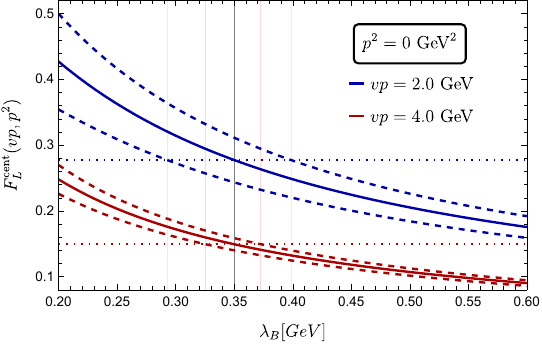} \par
    \caption{Predicted $F_L$ at three kinematic points in $vp$ and $p^2$ as a function of $\lambda_B$. The horizontal dotted lines correspond to an ideal measurement of the form factor assuming the true value $\lambda_B=0.35\,$GeV. The faint vertical lines project the theoretical uncertainty on $\lambda_B$ from soft power corrections centered around the assumed true value of $\lambda_B$.} 
    \label{fig:lamB2}
\end{figure} 

For the left-handed form factor, we analyze how the theoretical uncertainty of $\lambda_B$ from the soft power corrections changes with the virtuality $p^2$ and $vp$, given an ideal measurement, assuming that the true value is $\lambda_B=0.35\,$GeV. 
We define the central theoretical prediction by the first line of~\eqref{eq:FFcomplete}, {\em excluding the soft twist-5,6 terms}, which we regard as an uncertainty 
of the truncation of the tower of higher-twist terms that all contribute at first subleading power in the soft region. Together with the uncertainty assigned to the other soft power corrections, this corresponds to $\sigma_L^{\rm soft}$ defined in~\eqref{eq:sigmaL}. We therefore write
\begin{align}\label{eq:F_cent-pm}
    F_i^{\rm cent}(vp,p^2)\big|_{\lambda_B} \pm \sigma_i^{\rm soft}(vp,p^2)\big|_{\lambda_B} \; , \quad i=L,R,P \,,
\end{align}
where the $\lambda_B$ subscript indicates that the two quantities depend on $\lambda_B$.

Fig.~\ref{fig:lamB2} shows the dependence of $F_L^{\rm cent}$ and its uncertainty band on $\lambda_B$, together with the projected theoretical uncertainty interval on the $\lambda_B$ axis around the true value $\lambda_B=0.35~{\rm GeV}$. The upper panel of Fig.~\ref{fig:lamB2} displays the effect of changing $p^2$ from $0$ to $-0.3\,\mbox{GeV}^2$, the lower 
the effect of increasing $vp$ from 2 to 4 GeV. We observe that choosing space-like virtuality or large ``energy'' $vp$ both decreases the form factor, but simultaneously reduces the uncertainty by about a factor of two. Combining both multiplies the effect. 

\begin{table}[t]
\renewcommand{\arraystretch}{1.2}
\begin{center}
    \begin{tabular}{ c | c || c }
    $vp$/GeV  & $p^2$/GeV$^2$  & $\Delta \lambda_B/\lambda_B$  \\
    \hline
  &&\\[-0.45cm]
     $2$ & $0$  & $\phantom{}^{+14\%}_{-16\%}$   \\[0.15cm]
    \hline
  &&\\[-0.45cm]
    $2$ & $-0.3$  & $\pm 8\%$  \\[0.1cm]
    \hline
  &&\\[-0.45cm]
    $4$ & $0$  & $\pm 7\%$   \\[0.1cm]
    \hline
  &&\\[-0.45cm]
   $4$ & $-0.3$  & $\pm 3\%$  \\[0.1cm]
    \end{tabular}
\end{center}
\caption{Relative uncertainty on $\lambda_B$ from soft power corrections for the four kinematic points discussed in the text.}
\label{tab:lambdaBuncertainty}
\end{table}

The relative uncertainties on $\lambda_B$ are quantified in Tab.~\ref{tab:lambdaBuncertainty}. The first entry corresponds to a situation that can be measured experimentally in $B\to \gamma\ell\nu_\ell$ decay, whereas the last can only be realized through lattice-QCD pseudo-measurements. The potential reduction of uncertainty in extracting $\lambda_B$ by about a factor of five is our main result, and demonstrates that the findings of the LO analysis in Sec.~\ref{sec:LO} remain intact after including radiative and power corrections. We also expect that this finding is generic and will hold not only for the adopted exponential model, but in general model ansatz. 
Of course, a complete uncertainty analysis must combine the soft power correction uncertainty with statistical and systematic uncertainties of the lattice calculation and with the uncertainties from perturbative scale variation, hadronic input parameters and the LCDA parametrization, but these are reducible and must be considered in connection with real (lattice) data.

\begin{figure}[t]
    \centering
    \includegraphics[width=0.7\linewidth]{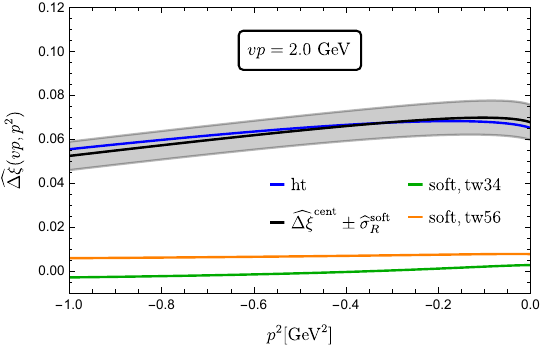}\par \vspace*{0.4cm}
    \includegraphics[width=0.7\linewidth]{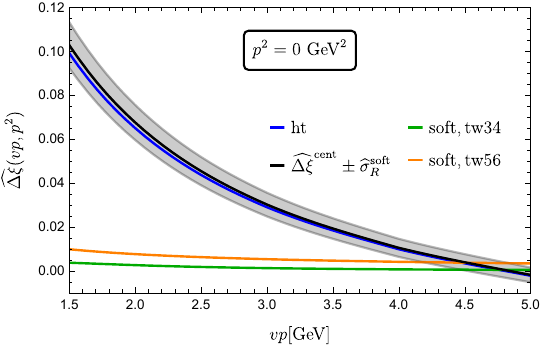}\par
    \caption{The total and individual contributions to $\widehat{\Delta\xi}=\Delta\xi/F_L^{\rm LP}$ according to the second line of \eqref{eq:FFcomplete} are shown.
    The hard-collinear and soft power corrections correspond to \eqref{eq:xiht}, \eqref{eq:xisoft34} and \eqref{eq:xisoft56}. The central value corresponds to the sum of the blue and green curves, and the grey band represents the uncertainty according to \eqref{eq:sigmaL}. 
    $\lambda_B=0.35~{\rm GeV}$.}
    \label{fig:DeltaXiPlots}
\end{figure} 

\subsection{The form factor \texorpdfstring{$F_R$}{FR}}
\label{subsec:FRNLP}

For the power-suppressed right-handed form factor $F_R$, the first non-vanishing contribution is the hard-collinear $\Delta\xi^{\rm ht}$. This form factor therefore primarily serves as a control channel rather than as a probe of $\lambda_B$. We study the dependence of the power-suppressed right-handed form factor relative to the leading-power left-handed one $\widehat{\Delta\xi}\equiv \Delta\xi/F_L^{\rm LP}$ on $vp$ and $p^2$ in Fig.~\ref{fig:DeltaXiPlots} to illustrate the size and behaviour of the hard-collinear and soft contributions. As before, we exclude the soft twist-5,6 contributions~in \eqref{eq:FFcomplete} from the central value and calculate the uncertainty bands according to~\eqref{eq:sigmaL} and~\eqref{eq:F_cent-pm}. 

For fixed $vp=2\,\mathrm{GeV}$, the hard-collinear higher-twist contribution amounts to about $6\%$ of $F_L^{\rm LP}$ over the displayed range of $p^2<0$. The soft contributions are substantially smaller and remain below $1\%$. As for $F_L$, the soft twist-5,6 corrections vary only mildly with $p^2$ and are larger than the soft twist-3,4 contribution. At fixed $p^2=0$, increasing $vp$ from $2$ to $4\,\mathrm{GeV}$ reduces the normalized hard-collinear contribution by almost one order of magnitude. The normalized soft contributions also decrease with increasing $vp$ and remain at the sub-percent level. In both panels, the central-value curve closely follows the hard-collinear twist-3,4 contribution, with only a small shift by the soft twist-3,4 correction. Therefore, the right-handed form factor $F_R$ mainly serves as a control channel for hard-collinear higher-twist corrections.

\subsection{The form factor \texorpdfstring{$F_P$}{FP}}
\label{subsec:FPNLP}

\begin{figure}[t]
    \centering
    \includegraphics[width=0.7\linewidth]{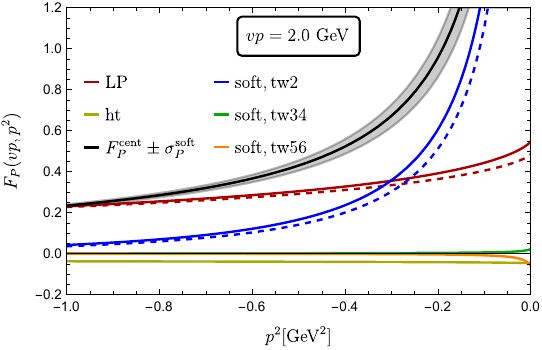} \par \vspace*{0.4cm}
    \includegraphics[width=0.7\linewidth]{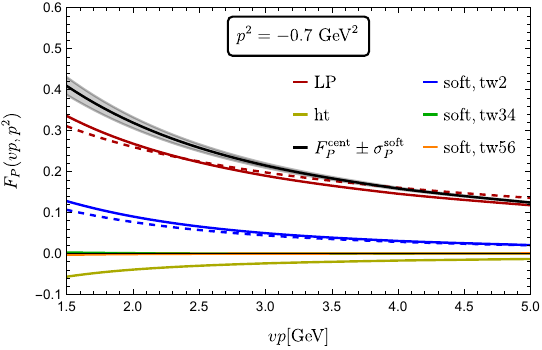} \par
    \caption{Results for the pseudoscalar form factor $F_P$ in \eqref{eq:FFcomplete}. The individual contributions correspond to \eqref{eq:FPfactorization}, \eqref{eq:xiPht}, \eqref{eq:xiPsoftLP}, \eqref{eq:xiPsoft34} and \eqref{eq:xisoft56}. The two dashed lines represent the leading-order LP term and soft twist-2 correction, respectively. The central value does not include the twist-5,6 terms. The error $\sigma_P^{\rm soft}$ is calculated according to \eqref{eq:sigmaL}.
    $\lambda_B=0.35~{\rm GeV}$.}
    \label{fig:scalarsoft}
\end{figure}

The pseudoscalar form factor $F_P$ also primarily serves as a control of theoretical systematics, since the large soft twist-2 correction limits its use as a probe of $\lambda_B$. Larger statistical uncertainties from lattice simulations in this channel may further reduce the precision compared to~$F_R$.

Fig.~\ref{fig:scalarsoft} shows the individual contributions together with the central value and its uncertainty band as functions of $vp$ and $p^2$. As before, we obtain the central value from~\eqref{eq:FFcomplete}, excluding the soft twist-5,6 contributions, which enter only through the uncertainty estimate~\eqref{eq:sigmaL}. 
In both panels of Fig.~\ref{fig:scalarsoft}, the LP QCDF result and the soft twist-2 contribution provide the largest contributions over most of the displayed range, while the higher-twist terms are considerably smaller. Near $p^2=0$, the soft twist-2 contribution dominates due to the pion-pole factor $1/(m_\pi^2-p^2)$ and the small pion mass. 
To suppress this enhancement, we choose a larger space-like virtuality than for $F_L$, setting $p^2=-0.7\,\mathrm{GeV}^2$ in the lower panel of Fig.~\ref{fig:scalarsoft}. At this virtuality and $vp=2\,\mathrm{GeV}$, the soft twist-2 correction amounts to about $30\%$ of the LP result. Depending on the chosen kinematic point, $F_P$ mainly serves as a control channel for the model of soft corrections. 


\section{Conclusion}
\label{sec:conclusion}

In this paper, we proposed a novel approach to determining the first inverse moment $\lambda_B^{-1}(\mu)$ and obtaining information on the shape of the leading-twist $B$-meson light-cone distribution amplitude (LCDA) $\phiB(\omega;\mu)$ from lattice simulations of Euclidean current correlation functions. Lattice simulations can evaluate these correlation functions at kinematic points beyond those accessible in $B$-meson decays. In addition, correlation functions with currents that are not necessarily realized by physical processes in Nature can be simulated. Future lattice data can therefore provide pseudo-measurements complementary to, and, as shown here, potentially more powerful than, experimental measurements of the branching ratios for the radiative $B\to\gamma\ell\nu_\ell$ and the four-lepton $B\to\ell\nu_\ell\ell\bar\ell$ decays.

As first examples, we studied the correlation function of the electromagnetic and the flavour-changing weak currents appearing in the Standard Model, as well as a pseudoscalar-scalar correlator, and their sensitivity to the inverse $B$-meson LCDA moment $\lambda_B$. At leading power (LP) in the heavy-quark and large-energy expansion, and at leading order (LO) in the strong coupling, the respective form factors depend on the generalized inverse moment $\lambda_B^{-1}(vp,p^2;\mu)$, so that calculations at different kinematic points probe $\lambda_B$ and, to a certain extent, the shape of $\phiB(\omega)$. At subleading power in the $1/vp$ and $1/m_b$ expansion, higher-twist hard-collinear and soft contributions enter the form factors. These soft contributions are the most difficult to control theoretically. We calculate the soft corrections from the discontinuities of the higher-twist corrections up to twist-5,6 by means of a light-cone sum rule. To estimate their uncertainty, we add in quadrature the last computed terms at each twist order. 
We observe a significant suppression of this uncertainty in all relevant channels for Euclidean virtuality $p^2<0$ of the flavour-diagonal external current and also for larger ``energy'' $vp$, in particular relative to physical $B$-meson decay kinematics, which is the main result of this work.

Based on this analysis, we find the left-handed helicity form factor $F_L$ of the vector-axialvector correlation function to be the most promising candidate for an extraction of $\lambda_B$. In this case, the reduction of the uncertainties from soft effects relative to the on-shell  kinematics $p^2=0$ with a physical value of $vp=2~{\rm GeV}$ is substantial.  Choosing $-p^2=0.3~{\rm GeV}^2$ or $vp=4~{\rm GeV}$ reduces the projected uncertainty (from soft corrections) on $\lambda_B$ by a factor of two. Combining both  improves it from  $\ ^{+14}_{-16}\%$ to $\pm 3\%$ for an assumed true value of $\lambda_B=0.35~{\rm GeV}$. From this perspective, lattice simulations at unphysical kinematic points seem particularly beneficial for an increased sensitivity of the correlation function to $\phiB(\omega)$.  

In contrast to $F_L$, the right-handed helicity form factor $F_R$ and the pseudoscalar form factor $F_P$ are less sensitive to $\phiB(\omega)$. Instead, they serve as independent control channels for power corrections. $F_R$ is power suppressed due to helicity conservation and probes hard-collinear higher-twist contributions. The form factor $F_P$, on the other hand, allows one to test the model-dependent estimate of soft power corrections based on the dispersive sum rule, since for small negative $p^2$, the soft twist-2 contributions exceed the QCD factorization result at LP. 
Correlation functions with pseudoscalar-scalar currents are expected to suffer from larger statistical uncertainties in lattice calculations, and we expect a lower precision in comparison to the control channel $F_R$ for hard-collinear effects.

In summary, we focused on controlling the soft corrections in this work, since their comparatively poor theoretical understanding constitutes a major obstacle to the determination of the $B$-meson LCDA from correlation functions. The eventual determination of $\lambda_B$ from experimental or lattice data will require the additional analysis of uncertainties from scale variation, LCDA model dependence and input parameters. An indication of these uncertainties is provided by the $p^2=0$ analysis performed in Ref.~\cite{Beneke:2018wjp}. 
We expect that different interpolating currents offer complementary information and have different advantages in the continuum and on the lattice. Their combined study can provide independent tests of the treatment of power corrections and improve the sensitivity to the parameters of $\phiB(\omega)$. The results of this work therefore motivate dedicated lattice calculations across different channels and kinematic regions. We look forward to such a combined analysis, once lattice data in the relevant kinematic regimes become available.

\section*{Acknowledgements}

The research of P.B. was funded by the European Union's Horizon 2020 Research and Innovation Program under the Marie Sk\l{}odowska-Curie grant agreement No. 101146976.
The work of V.B. was supported by the Deutsche Forschungsgemeinschaft (DFG) research unit FOR 2926, project number 40824754.
Y.J. is grateful for the support from the National Natural Science Foundation of China under Grant Nos.~12535006 and 12647103, from the Guangdong Basic and Applied Basic Research Foundation under Grant No. 2026A1515011306, and from the University Development Fund of the Chinese University of Hong Kong, Shenzhen, under Grant No. UDF01003869. J.-N.T. gratefully acknowledges financial support from the Swiss National Science Foundation (Project No.~PCEFP2\_194272) and the Marianne-Plehn-Programm.

\appendix
\section{Parameters, implementation and reference values}
\label{app:parameters}
\subsection{Input parameters}
\label{app:inputs}
We use the input parameters listed in Table~\ref{table:parameters}.
\begin{table}[h]
\renewcommand{\arraystretch}{1.2}
\begin{center}
    \begin{tabular}{| c | c | c | c |}
    \hline
    $\mu_0$  &  1 GeV  & $\mu $ & $  1.5~\rm{GeV}$ \\
    \hline
    $\Lambda^{(4)}_{\rm QCD}$ & $ 0.291552~\rm{GeV}$ & $\alpha_s(\mu) $ & $ 0.348929$ \\
    \hline 
    $m_B$& 5.27929~\rm{GeV} & $f_B $ & $ 192~\rm{MeV}$ \\ \hline 
    $m_b$ & $ 4.78~\rm{GeV}$ & $\bar\Lambda$  &  $ m_B-m_b$\\
    \hline
    $m_\rho$ & $0.77526$~GeV & $m_\pi$ & $0.135~\rm{GeV}$ \\
    \hline
    $s_0$ & $1.5~\rm{GeV}^2$& $s_{0,P}$ & $1.75~{\rm GeV}^2$ \\ \hline
    $M^2$ & $1.25~\rm{GeV}^{2}$ & $M^2_P$ & $2.5~{\rm GeV}^2$ \\ \hline
    $\lambda_E^2$ & $0.03~\rm{GeV}^2$ & $\lambda_H^2 $ & $ 0.06~\rm{GeV}^2$\\
    \hline
    $\vev{\bar uu}(\mu_0)$ & $-(240~\rm{MeV})^3$ &  &   \\ 
    \hline
    \end{tabular}
\end{center}
\caption{Numerical values of the input parameters. The strong coupling $\alpha_s(\mu)$ is computed with three-loop accuracy from the four-flavour parameter $\Lambda_{\rm QCD}^{(4)}$ corresponding to $\alpha_s^{(5)}(m_Z)=0.1180$ after decoupling of the bottom quark at the scale $m_b$. The subscript $P$ refers to the (pseudo-) scalar channel.}
\label{table:parameters}
\renewcommand{\arraystretch}{1.0}
\end{table}

\subsection{Implementation notes}
\label{sec:app:implementation}

In this appendix, we present details on the numerical evaluation of the leading-power factorization formulas. We resum logarithms between the hard scale $\mu_h\sim m_b$ and the common hard-collinear factorization scale $\mu$ by evolving the hard matching coefficients $C_i^{(A0)}$ and the factor $K$ according to
\begin{align}
   C_i^{(A0)}(2vp,m_b;\mu) &= U_1(vp;\mu,\mu_h) C_i^{(A0)}(2vp,m_b;\mu_h) \, , \qquad i=V,P \, , \notag \\ 
   K^{-1}(\mu) &= U_2^{-1}(\mu,\mu_h) K^{-1}(\mu_h) 
   \,,
\end{align}
where $U_1$ denotes the universal evolution factor of the leading-power SCET currents. The explicit expressions for the evolution factors read \cite{Beneke:2011nf}
\begin{align}
    U_1 &=\,\exp\left(\, 
-\frac{\Gamma_0}{4\beta_0^2} \left( 
\frac{4\pi}{\alpha_s(\mu_h)}\left[\ln r-1+\frac{1}{r}\right]  
-\frac{\beta_1}{2 \beta_0} \,\ln^2 r 
+\left(\frac{\Gamma_1}{\Gamma_0}-\frac{\beta_1}{\beta_0}\right) 
\left[r-1-\ln r\right]\right) 
\right) 
\notag \\[0.2cm] 
&  
\times\,\left(\frac{2 vp}{\mu_h}\right)^ 
{-\frac{\Gamma_0}{2\beta_0} \ln r}  
 r^{-\frac{\gamma_0}{2\beta_0}}  
\times \Bigg[1 - \frac{\alpha_s(\mu_h)}{4\pi}\,\frac{\Gamma_0}{4\beta_0^2} 
\,\bigg(\frac{\Gamma_2}{2\Gamma_0} \left[1-r\right]^2  
+\frac{\beta_2}{2\beta_0} \left[1-r^2+2 \ln r\right]  
\notag \\[0.2cm] 
& 
-\,\frac{\Gamma_1\beta_1}{2\Gamma_0\beta_0}  
\left[3-4 r+r^2+2 r \ln r\right]  
+\frac{\beta_1^2}{2\beta_0^2} \left[1-r\right]\left[1-r-2\ln r\right] 
\bigg) 
\notag \\[0.2cm] 
& 
+\,\frac{\alpha_s(\mu_h)}{4\pi}\left( 
\ln\frac{2vp}{\mu_h}  
\left(\frac{\Gamma_1}{2\beta_0}-\frac{\Gamma_0\beta_1}{2\beta_0^2}\right) 
+\frac{\gamma_1}{2\beta_0}-\frac{\gamma_0\beta_1}{2\beta_0^2}\right) 
\left[1-r\right] + {\cal O}(\alpha_s^2)\Bigg]  
 \label{eq:U1} \; , \\
    U_2 &= 
 r^{-\frac{\gamma_{0,\rm hl}}{2\beta_0}}  
\times \Bigg[1  
+\,\frac{\alpha_s(\mu_h)}{4\pi}\left(  
\frac{\gamma_{1,\rm hl}}{2\beta_0}-\frac{\gamma_{0,\rm hl}\beta_1}{2\beta_0^2}\right) 
\left[1-r\right] + {\cal O}(\alpha_s^2)\Bigg]  
 \label{eq:U2}\; , 
\end{align}
where $r=\alpha_s(\mu)/\alpha_s(\mu_h)$. The coefficients $\gamma_n$ and $\gamma_{n,\mathrm{hl}}$ entering the evolution factors are given in (A.5) and (A.6) of Ref.~\cite{Beneke:2011nf}, respectively. For the cusp anomalous dimension $\Gamma_i$, see also Appendix~\ref{app:twoloop}. We use three-loop running of $\alpha_s$ with $n_f=4$ and the input parameters specified in Table~\ref{table:parameters}. For $vp=2.0\,\mathrm{GeV}$, $\mu=1.5\,\mathrm{GeV}$ and $\mu_h=m_b$, for example, we obtain $U_1(vp;\mu,m_b) = 1.1191$ and $U_2^{-1}(\mu,m_b)=0.8821$.

For the numerical evaluation, we denote all terms explicitly proportional to $\alpha_s(\mu_h)$ in the square brackets of~\eqref{eq:U1} and~\eqref{eq:U2} by $dU_1$ and $dU_2$, respectively. The resummed prefactors outside these brackets are kept unexpanded. When combining the evolution factors with the hard matching coefficients, $K^{-1}$ and the jet functions, we consistently neglect products of two or more explicit NLO corrections. For example,
\begin{align}
    \bigg( 1 + \alpha_s L_1 \bigg) \bigg( 1+ \alpha_s L_2 \bigg) = 1 + \alpha_s (L_1+L_2) + \mathcal{O}(\alpha_s^2 L_1L_2) \; .
\end{align}
The inverse evolution factor is treated consistently with this prescription,
\begin{align}
   U_2^{-1} &= 
 r^{\frac{\gamma_{0,\rm hl}}{2\beta_0}}  
\times \Bigg[1  
-\,\frac{\alpha_s(\mu_h)}{4\pi}\left(  
\frac{\gamma_{1,\rm hl}}{2\beta_0}-\frac{\gamma_{0,\rm hl}\beta_1}{2\beta_0^2}\right) 
\left(1-r\right) + {\cal O}(\alpha_s^2)\Bigg]  
 \notag \; . 
\end{align}
For the reference scales specified above, the relative corrections to the evolution factors $U_1$ and $U_2^{-1}$ are $dU_1=-0.0051$ and $-dU_2=-0.0097$, respectively.

\subsection{Evolution of the \texorpdfstring{$B$}{B}-meson LCDA}
\label{app:sec:BLCDA_evolution}

The leading-twist $B$-meson LCDA is evolved from $\mu_0=1\,\mathrm{GeV}$ to $\mu=1.5\,\mathrm{GeV}$ with the two-loop evolution equation presented in Appendix~\ref{app:twoloop}. The same perturbative prescription and evolved LCDA are used for the soft contributions derived from the leading-power expressions. For the higher-twist contributions, we use the tree-level LCDA models given in Appendix~\ref{app:HT} without renormalization-group (RG) evolution.

For benchmark comparisons, we present results of the one-loop and two-loop evolution for the exponential model in Tab.~\ref{tab:phiplus_evolution}. The analytic one-loop solution is given in Appendix A of Ref.~\cite{Beneke:2018wjp}. We compare this analytic solution with the numerical one- and two-loop results obtained from solving the integro-differential renormalization-group equation (RGE) in~\eqref{eq:evolution2L} by discretizing the values of $\omega$. To this end, we introduce a lower $\omega_{\rm min}=10^{-7}$ GeV and an upper $\omega_{\rm max}=10^4$ GeV cutoff. We then divide the interval $[\omega_{\min},\omega_{\max}]$ into $N=1100$ logarithmically distributed subintervals. In this way, we obtain a coupled system of $N$ differential equations that we solve numerically. Under variation of $\omega_{\rm min},\omega_{\rm max}$ and $N$, the solution is stable at the sub-percent level. Below $\omega_{\rm min}$ and above $\omega_{\rm max}$, the numerical solution is matched to the analytically known asymptotic behaviour of the LCDA $\phi_+(\omega)$ at leading-logarithmic (LL) accuracy~\cite{Lange:2003ff}. The complete solution reads
\begin{align}
    \phiB^{\rm 1L/2L}(\omega;\mu) &= \theta(\omega_{\rm min}-\omega) \frac{\omega}{\omega_{\rm min}} \phiB^{\rm disc}(\omega_{\rm min};\mu)  + \theta(\omega_{\rm max}-\omega)\theta(\omega-\omega_{\rm min}) \phiB^{\rm disc}(\omega;\mu)  \notag \\*
    &+ \theta(\omega-\omega_{\rm max})\, \bigg( \frac{\omega}{\omega_{\rm max}} \bigg)^{-1-a(\mu,\mu_0)} \phiB^{\rm disc}(\omega_{\rm max};\mu) \;,
\end{align}
where we obtain $\phiB^{\rm disc}(\omega)$ from the discretization method. Above $\omega_{\rm max}$, we evaluate $a(\mu,\mu_0)$ from~\eqref{eq:aQCD} below in the LL approximation.

\begin{table}[t]
\renewcommand{\arraystretch}{1.2}
\begin{center}
    \begin{tabular}{| c | c | c | c | c | c | c | c | c | c | c | c | c |}
    \hline
    $\omega$ in GeV & $0.1$ & $0.5$ & $1.0$ & $2.0$ & 5.0 & 10.0 & 20.0 & 100.0  \\ \hline
    $\phi_+(\omega;\mu_0)$ & $0.6135$& $ 0.9782$ &$ 0.4688$&$ 0.0539$ & $0.00003$&$ 0.0$&$ 0.0$&$ 0.0$ \\ \hline
    $\phi_+(\omega;\mu)$ & $0.5092$ &$ 0.8677$ &$ 0.4767$&$ 0.1072$ & $0.02154$  &$ 0.01055$  &$ 0.00541$  &$ 0.00121$ \\
    \hline
    $\phi_+^{\rm 1L}(\omega;\mu)$ & $0.5061$&$ 0.8620$&$ 0.4732$&$ 0.1061$ & $0.02125$&$ 0.0104$&$ 0.0053$&$ 0.0012$ \\ \hline
    $\phi_+^{\rm 2L}(\omega;\mu)$ & $0.4963$&$ 0.8621$&$ 0.4793$&$ 0.1107$ & $0.0229$&$ 0.0112$&$ 0.0058$&$ 0.0013$ \\ \hline
    \end{tabular}
\end{center}

\caption{Values of the $B$-meson LCDA in units of $\mathrm{GeV}^{-1}$ at selected values of $\omega$, using the exponential model as input at the soft scale $\mu_0=1\,\mathrm{GeV}$ with $\lambda_B(\mu_0)=0.35\,\mathrm{GeV}$. $\phi_+(\omega;\mu)$ denotes the analytic one-loop evolution to the hard-collinear scale $\mu=1.5~{\rm GeV}$. Furthermore, $\phi_+^{\rm 1L}(\omega;\mu)$ and $\phi_+^{\rm 2L}(\omega;\mu)$ denote numerical solutions obtained from discretization of the evolution equation. At one-loop (two-loop) evolution, we include $\Gamma_{\rm cusp}$ at two loops (three loops) and $\gamma_+$ at the one-loop (two-loop) order. }

\renewcommand{\arraystretch}{1.0}
\label{tab:phiplus_evolution}
\end{table}

At one-loop order, we note that the analytic and numerical solutions $\phi_+$ and $\phi_+^{\rm 1L}$ in Table~\ref{tab:phiplus_evolution} differ at the percent level. This difference can be traced back to contributions from the three-loop beta function, whose effects are not fully retained in the analytic evolution factors but included in the numerical solution. For example, the perturbative expansion of evolution integrals like
\begin{align}
a(\mu,\mu_0) = -\int_{\mu_0}^\mu \frac{d\mu'}{\mu'} \Gamma_{\rm cusp}(\alpha_s(\mu'))  \overset{\rm LL}{=} \frac{\Gamma_0}{2\beta_0} \ln \bigg( \frac{\alpha_s(\mu)}{\alpha_s(\mu_0)}\bigg)  \label{eq:aQCD}
\end{align} 
omits some higher-order contributions generated by three-loop running of $\alpha_s$ at the stated NLL accuracy of the analytic solution. In the numerical solution, we integrate $\Gamma_{\rm cusp}$ in \eqref{eq:aQCD} between $\mu_0$ and $\mu$ exactly, so that the complete three-loop dependence in the running is kept. 

\subsection{Breakdown of form factor values}

In Table~\ref{table:vectorFFs}, we show the individual contributions to the form factors for the (axial-)vector and (pseudo-)scalar currents. The notation follows \eqref{eq:FF}, \eqref{eq:powercorrections}, \eqref{eq:xihtsplit}.

\begin{table}[h]
\renewcommand{\arraystretch}{1.2}
\begin{center}
    \begin{tabular}[t]{| c | r | r |}
    \hline
    & $p^2=0$ & $p^2=-0.3~{\rm GeV}^2$ \\
    \hline \hline
    $F_L^{\rm cent}$ & $0.2773$ & $0.2116$ \\
    \hline
    $F_L^{\rm LP}$ & $0.3776$ & $0.2710$ \\
    \hline
    $\xi^{1/vp}$ & $-0.0813$ & $-0.0467$ \\
    \hline
    $\xi^{1/m_b}$ & $-0.0115$ & $-0.0106$ \\
    \hline
    $\xi^{\rm soft}_{\rm tw2}$ & $-0.0266$ & $-0.0046$ \\
    \hline
    $\xi_{\rm tw 34}^{\rm soft}$ & $0.0191$ & $0.0024$ \\
    \hline
    $\xi_{\rm tw 56}^{\rm soft}$ & $0.0165$ & $0.0110$ \\
    \hline \hline
    $F_R^{\rm cent}$ & $0.0255$ & $0.0184$ \\
    \hline
    $\Delta \xi^{1/vp}$ & $0.0422$ & $0.0360$ \\
    \hline
    $\Delta \xi^{1/m_b}$ & $-0.0177$ & $-0.0177$ \\
    \hline
    $\Delta \xi_{\rm tw 34}^{\rm soft}$ & $0.0010$ & $0.00004$ \\
    \hline
    $\Delta \xi_{\rm tw 56}^{\rm soft}$ & $0.0029$ & $0.0019$ \\
    \hline
    \end{tabular}
    \quad
    \begin{tabular}[t]{| c | r | r |}
    \hline
    & $p^2=0$ & $p^2=-0.3~{\rm GeV}^2$ \\
    \hline \hline
    $F_P^{\rm cent}$ & $ 10.7713$ & $0.6708$ \\
    \hline
    $F_P^{\rm LP}$ & $0.5470$ & $0.3544$ \\
    \hline
    $\xi_P^{1/vp}$ & $-0.0187$ & $-0.0137$ \\
    \hline
    $\xi_P^{1/m_b}$ & $-0.0291$ & $-0.0282$ \\
    \hline
    $\xi_{P,\rm tw2}^{\rm soft}$ & $10.2511$ & $0.3563$ \\
    \hline
    $\xi_{P, \rm tw 34}^{\rm soft}$ & $0.0210$ & $0.0019$ \\
    \hline
    $\xi_{P, \rm tw 56}^{\rm soft}$ & $-0.0593$ & $-0.0035$ \\
    \hline
    \end{tabular}
\end{center}
\caption{Individual contributions to the form factors $F_L$ and $F_R$ (left) and $F_P$ (right) for $p^2=0$ and $p^2=-0.3\,\mathrm{GeV}^2$. Both tables use the exponential model with two-loop evolution of the leading-twist LCDA in the leading-power and associated soft contributions. The higher-twist contributions use unevolved LCDAs. The results are evaluated at the hard-collinear factorization scale $\mu=1.5~{\rm GeV}$ for $vp=2.0~{\rm GeV}$ and $\lambda_B(\mu_0)=0.35~{\rm GeV}$, with $\mu_0=1~{\rm GeV}$. The twist-5,6 contributions are listed separately and are not included in the central values $F_L^{\rm cent}$, $F_R^{\rm cent}$ and $F_P^{\rm cent}$.}
\label{table:vectorFFs}
\renewcommand{\arraystretch}{1.0}
\end{table}

\section{Leading-power contributions}
\label{sec:LPC}

At leading power, the left-handed form factor obeys the factorization formula
\begin{align}
    F_L^{\rm LP}(vp,p^2) &= F_V^{\rm LP}(vp,p^2) = F_A^{\rm LP}(vp, p^2) \label{eq:FLPNLO} \\
    &= e_u f_B m_B K^{-1}(\mu) C_V^{(A0)}(2vp,m_b;\mu) \int^\infty_0\frac{d\omega}{2vp\,\omega-p^2} \,J_{V} (2vp\,\omega, p^2;\mu)\phi_+(\omega;\mu)\, .   \notag 
\end{align}
Here, with $x = 2vp/m_b$ and $\bar{x} = 1-x$, the hard matching coefficient reads \cite{Bauer:2000yr}
\begin{align}
    C_V^{(A0)}(2vp,m_b;\mu) &= 1+\frac{\alpha_sC_F}{4\pi}\left[-2\ln^2\frac{\mu}{2vp}-5\ln\frac{\mu}{2vp}-\frac{3-2x}{\bar x}\ln x-2\Li_2(\bar x)-6-\frac{\pi^2}{12}\right]\,, \label{eq:CV}
\end{align}
and the jet function reads \cite{Wang:2016qii} 
\begin{align}
    J_{V}(2vp\,\omega, p^2;\mu)&= 1+\frac{\alpha_sC_F}{4\pi}\left[\ln^2\frac{\mu^2}{2vp\,\omega-p^2}-\frac{\pi^2}{6}-1\right. \notag \\
    &\qquad\qquad\left.-\frac{p^2}{2vp\,\omega}\ln\left(1-\frac{2vp\,\omega}{p^2}\right)\left(\ln\frac{\mu^2}{-p^2}+\ln\frac{\mu^2}{2vp\,\omega-p^2}+3\right)\right]\, , \label{eq:JV}
\end{align}
where $\mu$ denotes the factorization scale. $K(\mu)$ in \eqref{eq:FLPNLO} matches the physical $B$-meson axialvector decay constant $f_B$ to the HQET $B$-meson decay constant $ F_B(\mu)$ according to
\begin{align}
 f_B\sqrt{m_B} = F_B(\mu) K(\mu) = F_B(\mu)\left[1+\frac{\alpha_sC_F}{4\pi}\left(3\ln\frac{m_b}{\mu}-2\right) + {\cal O}(\alpha_s^2)\right]\, .\label{eq:K}
 \end{align}

For the pseudoscalar form factor, the corresponding leading-power factorization formula reads
\begin{align}
F_{P}^{\rm LP} (vp,p^2)&=e_u f_B m_B K^{-1}(\mu) C_P^{(A0)}(2vp,m_b;\mu) \int^\infty_0\frac{d\omega}{2vp\,\omega-p^2}\,J_P(2vp\,\omega,p^2;\mu)\phi_+(\omega;\mu)\,, \label{eq:FSLP}
\end{align}
with the hard coefficient function in the scalar channel \cite{Bauer:2000yr,Beneke:2004rc} 
\begin{align}
C_P^{(A0)}(2vp,m_b;\nu,\mu) &=1+\frac{\alpha_s C_F}{4\pi}\left[-2\ln^2\frac{\mu}{2vp}+\ln\frac{x\mu}{2vp}+6\ln\frac{\nu}{\mu}-2\Li_2(\bar x)+\frac{2}{\bar x}\ln x-\frac{\pi^2}{12}\right]\, .
\label{eq:CP}
\end{align}
Here, $\nu$ denotes the $\overline{\mathrm{MS}}$ renormalization scale of the flavour-changing scalar QCD current, while $\mu$ denotes the SCET factorization scale. For the numerical evaluation, we choose $\nu=m_b$ and keep this scale fixed when evolving $C_P^{(A0)}$ from $\mu_h$ to $\mu$ with $U_1$.
The jet function takes the form 
\begin{align}
J_P(2vp\,\omega,p^2;\nu_5,\mu)&= 1+\frac{\alpha_sC_F}{4\pi}\left[\ln^2\frac{\mu^2}{2vp\,\omega-p^2}+3\ln\frac{\mu^2}{2vp\,\omega-p^2}+6\ln\frac{\nu_5}{\mu}-\frac{\pi^2}{6}+5\right.\notag\\
&\qquad\qquad\left.-\frac{p^2}{2vp\,\omega}\ln\left(1-\frac{2vp\,\omega}{p^2}\right)\left(\ln\frac{\mu^2}{-p^2}+\ln\frac{\mu^2}{2vp\,\omega-p^2}\right)\right]\,,
\label{eq:JP}
\end{align}
where $\nu_5$ denotes the renormalization scale of the pseudoscalar current $j_5$. Whereas we keep the renormalization scale of the flavour-changing scalar current fixed at $\nu=m_b$, we identify $\nu_5$ with the typical hard-collinear scale $\mu$ of the jet function in our numerical analysis. For $\nu_5=\mu$, \eqref{eq:JP} agrees with~(3.47) of Ref.~\cite{Han:2023pgf} upon the leading-power identifications $n\cdot p\to 2vp$ and $\bar n\cdot p\to p^2/(2vp)$.


\section{Power-suppressed contributions}
\label{sec:app:NLP}
The soft contributions associated with the leading-power factorization formulas are obtained using the dispersive construction described in Sec.~\ref{subsec:softNLP}. Including one-loop radiative corrections, they read
\begin{align}
\xi^{\rm soft}_{\rm tw2} (vp,p^2) &= e_u f_B m_B K^{-1}(\mu) C_V^{(A0)}(2vp,m_b;\mu)\nonumber \\*
&\times \int^{\frac{s_0}{2vp}}_0 \frac{d\omega'}{2vp\,\omega'-p^2}\left[\frac{2vp\,\omega'-p^2}{m_\rho^2-p^2}\,e^{-(2vp\,\omega'-m_\rho^2)/M^2}-1\right]\phi^{\rm eff}(\omega';\mu)\, , \label{eq:xisoftLP} \\
\Delta\xi_{\rm tw2}^{\rm soft}(vp,p^2) &= 0\,, \\
\xi^{\rm soft}_{P,\rm tw2} (vp,p^2) &= e_u f_B m_B K^{-1}(\mu) C_P^{(A0)}(2vp,m_b;\mu) \nonumber \\
& \times \int^{\frac{s_{0,P}}{2vp}}_0 \frac{d\omega'}{2vp\,\omega'-p^2}\left[\frac{2vp\,\omega'-p^2}{m_\pi^2-p^2}\,e^{-(2vp\,\omega'-m_\pi^2)/M_P^2}-1\right]\phi_P^{\rm eff}(\omega';\mu)\, , \label{eq:xiPsoftLP}  
\end{align}
where $m_\rho$ and $m_\pi$ are the masses of the $\rho$ meson and pion, respectively. We denote the effective continuum thresholds by $s_0$ and $s_{0,P}$, with corresponding Borel parameters $M^2$ and $M_P^2$, for the vector and pseudoscalar channels, respectively. 
The Borel transformation is introduced to suppress higher-twist contributions in the light-cone expansion and to reduce sensitivity to the continuum approximation. 
The effective LCDAs entering the soft contributions at NLO read
\begin{align}
    \phi^{\rm eff}(\omega';\mu) &= \phi_+(\omega';\mu) + \frac{\alpha_s(\mu)C_F}{4\pi}\bigg\{\left(\ln^2\frac{\mu^2}{2vp\,\omega'}+\frac{\pi^2}{6}-1\right)\phi_+(\omega';\mu)\notag\\
    &+\left(2\ln\frac{\mu^2}{2vp\,\omega'}+3\right) \omega' \int^\infty_{\omega'}d\omega\,\ln\frac{\omega-\omega'}{\omega'}\frac{d}{d\omega}\frac{\phi_+(\omega;\mu)}{\omega}\notag\\
    &-2\ln\frac{\mu^2}{2vp\,\omega'}\int^{\omega'}_0d\omega\,\ln\frac{\omega'-\omega}{\omega'}\frac{d}{d\omega}\phi_+(\omega;\mu)\notag\\
    &+\int^{\omega'}_0d\omega\,\ln^2\frac{\omega'-\omega}{\omega'}\frac{d}{d\omega}\left[\frac{\omega'+\omega}{\omega}\phi_+(\omega;\mu)\right]\bigg\}\, , \label{eq:phiPeff}\\
    \phi_P^{\rm eff}(\omega';\mu) &= \phi_+(\omega';\mu) + \frac{\alpha_s(\mu)C_F}{4\pi}\bigg\{\left(\ln^2\frac{\mu^2}{2vp\,\omega'}+3\ln\frac{\mu^2}{2vp\,\omega'}+\frac{\pi^2}{6}+5\right)\phi_+(\omega';\mu)\notag\\
    &+2 \omega' \ln\frac{\mu^2}{2vp\,\omega'} \int^\infty_{\omega'}d\omega \, \ln\frac{\omega-\omega'}{\omega'}\frac{d}{d\omega}\frac{\phi_+(\omega;\mu)}{\omega}\notag\\
    &-\left(2\ln\frac{\mu^2}{2vp\,\omega'}+3\right)\int^{\omega'}_0 d\omega\,\ln\frac{\omega'-\omega}{\omega'}\frac{d}{d\omega}\phi_+(\omega;\mu)\notag\\
    &+\int^{\omega'}_0 d\omega\,\ln^2\frac{\omega'-\omega}{\omega'}\frac{d}{d\omega}\left[\frac{\omega'+\omega}{\omega}\phi_+(\omega;\mu)\right]\bigg\}\, . \label{eq:phieff}
\end{align}

At tree level, the hard-collinear NLP corrections in the vector channel $\xi^{\rm ht}$ and $\Delta\xi^{\rm ht}$ read 
\begin{align}
\xi^{\rm ht} (vp, p^2) =& 
\,\frac{e_u f_B m_B}{2vp} \int^\infty_0 d\omega\,\Bigg\{\,\frac{2vp\big[\omega^2\phi_+(\omega)-4g_+(\omega)\big]}{(2vp\,\omega-p^2)^2}-\frac{\omega\,\phi_+(\omega)}{2vp\,\omega-p^2}
\notag\\ 
& +\int^\infty_0\frac{d\xi}{\xi}\,\bigg[\ln\left(1+\frac{2vp\,\xi}{2vp\,\omega-p^2}\right)\frac{\psi_4(\omega,\xi)}{vp\,\xi}
 -\frac{2vp\, \xi\,\widetilde\psi_4(\omega,\xi)}{(2vp\,\omega-p^2)(2vp\,(\omega+\xi)-p^2)}
\notag\\ &  -\left(\frac{1}{2vp\,\omega-p^2}+\frac{1}{2vp\,(\omega+\xi)-p^2}\right)\psi_4(\omega,\xi)\bigg]\Bigg\} \notag\\ &
+ \, \frac{e_u f_B m_B}{2m_b}\int^\infty_0d\omega\,\Bigg\{\,\frac{(\bar\Lambda-\omega)\phi_+(\omega)+\Phi_\pm(\omega)}{2vp\,\omega-p^2}
\notag\\ & 
-\int^\infty_0d\xi\left[\ln\left(1+\frac{2vp\,\xi}{2vp\,\omega-p^2}\right)\frac{\phi_3(\omega,\xi)}{vp\,\xi^2}\right.
\left.-\,\frac{2\phi_3(\omega,\xi)}{(2vp\,\omega-p^2)\xi}\right]\Bigg\}\,,\notag
\\[0.2cm]
\Delta\xi^{\rm ht}(vp,p^2) =&\, \frac{e_u f_B m_B}{2vp}\int^\infty_0d\omega\,\frac{\omega\,\phi_+(\omega)}{2vp\,\omega-p^2} +\frac{e_b f_B m_B}{2m_bvp}\,, 
\label{eq:xiht}
\end{align}
where $e_b$ is the electric charge of the $b$ quark and 
$\bar{\Lambda}=m_B-m_b$. For $p^2=0$, these expressions reproduce the corresponding higher-twist corrections for real photon emission given in Ref.~\cite{Beneke:2018wjp}. We follow the definitions and conventions for the higher-twist $B$-meson LCDAs in Ref.~\cite{Braun:2017liq}, and define
\begin{align}
    \Phi_\pm (\omega) = \int_0^\omega d\xi \,\big[ \phi_+(\xi) - \phi_-(\xi) \big] \; .
\end{align}
For the form factor $F_P$, the corresponding hard-collinear NLP correction at tree level reads
\begin{eqnarray}
\xi_P^{\rm ht} (vp,p^2)
& =& \frac{e_u f_B m_B}{2vp} \int^\infty_0 d\omega\,\Bigg\{-\frac{2\omega(vp\,\omega - p^2)}{(2vp\,\omega-p^2)^2} \phi_+(\omega)-\frac{8vp\, g_+(\omega)}{(2vp\,\omega-p^2)^2}-\frac{2\Phi_\pm(\omega)}{(2vp\,\omega-p^2)}\notag\\
&&+ \,\int^\infty_0d\xi\,
\bigg[\,\frac{[\phi_3+\phi_4+\psi_4](\omega,\xi)}{vp\,\xi^2}\ln\left(1+\frac{2vp\,\xi}{2vp\,\omega-p^2}\right)\notag\\
&&-\,\frac{[2\phi_3+\psi_4-\widetilde\psi_4](\omega,\xi)}{(2vp\,\omega-p^2)\xi}- \frac{[2\phi_4+\psi_4+\widetilde\psi_4](\omega,\xi)}{(2vp\,(\omega+\xi)-p^2)\xi}\,\bigg] \,\Bigg\}\notag\\
&&+ \, \frac{e_u f_B m_B}{2m_b}\int^\infty_0d\omega\,\Bigg\{\,\frac{\bar\Lambda-\omega}{2vp\,\omega-p^2}\phi_+(\omega)+\frac{\Phi_\pm(\omega)}{2vp\,\omega-p^2}\notag\\
&&+\,\int^\infty_0 d\xi\,\left[\frac{2}{(2vp\,\omega-p^2)\xi}-\frac{1}{vp\,\xi^2}\ln\left(1+\frac{2vp\,\xi}{2vp\,\omega-p^2}\right)\right]\phi_3(\omega,\xi)\Bigg\} \nonumber \\
&&+ \, \frac{e_bf_Bm_B}{2m_bvp}\, . 
\label{eq:xiPht}
\end{eqnarray}

The soft corrections associated with the twist-3 and twist-4 contributions are obtained using the same dispersive construction as for the leading-power expressions. For $F_L$ and $F_R$, we find
\begin{align}
    \xi^{\rm soft}_{\rm tw34}(vp,p^2) & = \frac{e_u f_Bm_B}{2vp}\int^{\frac{s_0}{2vp}}_0\frac{d\omega'}{2vp\,\omega'-p^2}\left[\frac{2vp\,\omega'-p^2}{m_\rho^2-p^2}\,e^{-(2vp\,\omega'-m_\rho^2)/M^2}-1\right] 
 \notag \\
 &\qquad\qquad\qquad\times\left[\Xi_1(\omega')+\frac{vp}{m_b}\Xi_2(\omega')\right] \, , \label{eq:xisoft34} \\
    \Delta \xi_{\rm tw34}^{\rm soft}(vp,p^2) &=\frac{e_u f_Bm_B}{2vp}\int^{\frac{s_0}{2vp}}_0\frac{d\omega'}{2vp\,\omega'-p^2}\left[\frac{2vp\,\omega'-p^2}{m_\rho^2-p^2}\,e^{-(2vp\,\omega'-m_\rho^2)/M^2}-1\right]\omega'\phi_+(\omega')\, ,  
    \notag
\end{align}
where
\begin{align}
\Xi_1(\omega')  &= \omega'^2\frac{d}{d\omega'} \phi_+(\omega')-4\frac{d}{d\omega'} g_+(\omega') +\omega' \phi_+(\omega') - \int_0^\infty \frac{d\omega_2}{\omega_2} \,[\psi_4+\widetilde{\psi}_4](\omega',\omega_2) \notag \\*
&-\int_0^{\omega'} \frac{d\omega_2}{\omega_2}\, [\psi_4-\widetilde{\psi}_4](\omega'-\omega_2,\omega_2) + 2\int_0^{\omega'} d\omega_1 \int_{\omega'-\omega_1}^\infty \frac{d\omega_2}{\omega_2^2}  \psi_4(\omega_1,\omega_2)\, ,  \label{eq:Xi2}\\
\Xi_2(\omega') &= (\bar\Lambda-\omega')\phi_+(\omega') + \Phi_\pm(\omega') + 2\int^\infty_0 \frac{d\omega_2}{\omega_2}\phi_3(\omega',\omega_2)-2\int^{\omega'}_0 d\omega_1 \int_{\omega' - \omega_1}^\infty \frac{d\omega_2}{\omega_2^2}\phi_3(\omega_1,\omega_2)
\, .\notag
\end{align}
For $F_P$, the corresponding soft corrections read
\begin{align}
\xi_{P,\rm tw34}^{\rm soft}(vp,p^2) &= \frac{e_uf_Bm_B}{2vp}\int^{\frac{s_{0,P}}{2vp}}_0\frac{d\omega'}{2vp\,\omega'-p^2}\left[\frac{2vp\,\omega'-p^2}{m_\pi^2-p^2}\e^{-(2vp\,\omega'-m_\pi^2)/M_P^2}
-1\right]
\notag\\
&\times\left[\Xi_{P,1}(\omega')+\frac{vp}{m_b}\Xi_{P,2}(\omega')\right]\, , \label{eq:xiPsoft34}
\end{align}
with
\begin{align}
\Xi_{P,1}(\omega') &= \omega^{\prime \,2} \frac{d}{d\omega'} \phi_+(\omega') -4 \frac{d}{d\omega'}g_+(\omega') - 2 \Phi_\pm (\omega')  \nonumber \\ &-\int_0^\infty \frac{d\omega_2}{\omega_2}\,[2\phi_3+\psi_4-\widetilde\psi_4](\omega',\omega_2) - \int_0^{\omega'} \frac{d\omega_2}{\omega_2} \,[2\phi_4+\psi_4+\widetilde\psi_4](\omega'-\omega_2,\omega_2) \nonumber \\ &+2 \int_0^{\omega'} d\omega_1 \int_{\omega'-\omega_1}^\infty \frac{d\omega_2}{\omega_2^2}\, [\phi_3 + \phi_4 + \psi_4](\omega_1,\omega_2) \,, 
\notag\\
\Xi_{P,2}(\omega') &= \Xi_2(\omega')\, . \label{eq:XiS}
\end{align}

Finally, we estimate the contributions of twist-5 and twist-6 four-particle $B$-meson LCDAs using a factorization approximation in terms of lower-twist LCDAs and the quark condensate~\cite{Agaev:2010aq,Beneke:2018wjp}. These terms can be suppressed by only a single power of $\Lambda_{\rm QCD}/vp$, because the usual correspondence between collinear twist and power suppression breaks down due to the end-point enhancement, signaled by power divergences as $p^2\to0$. 
We follow the diagram labelling of Fig.~2 in Ref.~\cite{Beneke:2018wjp}, and list the individual diagrammatic contributions in the vector-axialvector channel at finite $p^2$, retaining terms that become power divergent in the limit $p^2\to 0$: 
\begin{align}
    T_{VW}^{\mu\nu(a)} &= \frac{e_u f_B m_B g_s^2 C_F \langle \bar u u \rangle}{48p^2 vp } \int_0^\infty d\omega \,\frac{\phi_-^{\rm WW}(\omega)}{2vp\,\omega -p^2} \,{\rm tr} \left\{ \gamma^\mu \gamma^\nu (1-\gamma_5) \slashed{v} \slashed{p}\right\} \, , \notag 
    \\ 
    T_{VW}^{\mu\nu(c)} &= -\frac{e_u f_B m_B g_s^2 C_F \langle \bar u u \rangle}{24 vp} \int_0^\infty  \frac{d\omega}{(2vp\,\omega -p^2)^2} \,{\rm tr} \left\{\gamma^\mu \gamma^\nu (1-\gamma_5) \Big(  \phi_+(\omega) \slashed{p}\slashed{v} + \phi_-^{\rm WW}(\omega) \slashed{v} \slashed{p} \Big)\right\}\,,  \notag
    \\ 
    T_{VW}^{\mu\nu(e)} &= -\frac{e_u f_B m_B g_s^2 C_F \langle \bar u u\rangle}{48 vp} \int_0^\infty d\omega \bigg[ 4g^{\mu\nu} \frac{vp}{p^2} \frac{\phi_+(\omega)}{2vp\,\omega-p^2} \notag \\
    &\quad+ \phi_-^{\rm WW}(\omega)\, {\rm tr}\left\{\gamma^\mu \gamma^\nu(1-\gamma_5)\slashed{v} \slashed{p}\right\} \bigg(  \int_0^1 du \frac{u(2-3u)}{(2vp\,\omega u -p^2)^2} + \frac{vp\,\omega}{p^2} \frac{1}{(2vp\,\omega-p^2)^2}  \bigg) \bigg] \,. \label{eq:TVW56}
\end{align}
Diagrams $(b)$ and $(d)$ contribute only at the next-to-next-to-leading power and are therefore omitted. 
For the corresponding contributions to the correlator $T_{PS}$, we find
\begin{align}
    T_{PS}^{(a)} &= -(vp)\, \frac{e_u f_B m_B g_s^2 C_F \langle \bar u u\rangle}{12p^2 vp} \int_0^\infty d\omega \,\frac{\phi_-^{\rm WW}(\omega)}{2vp\,\omega-p^2} \notag \,,  
    \notag \\*
    T_{PS}^{(b)} &=  
     (vp) \,\frac{e_u f_B m_B g_s^2 C_F \langle \bar u u\rangle}{12 vp} \int_0^\infty d\omega \,\frac{\phi_+(\omega)}{(2vp\,\omega -p^2)^2}  \, , 
     \notag \\ 
    T_{PS}^{(c)} &= -(vp)\, \frac{e_u f_B m_B g_s^2 C_F \langle \bar u u\rangle}{6 vp} \int_0^\infty  d\omega\, \frac{\phi_-^{\rm WW}(\omega) +\phi_+(\omega)}{(2vp\,\omega-p^2)^2} \, ,
    \notag \\
    T_{PS}^{(d)} &= -(vp) \,\frac{e_u f_B m_B g_s^2 C_F \langle \bar u u\rangle}{12 p^2vp} \int_0^\infty d\omega \,\bigg(\, \frac{\phi_-^{\rm WW}(\omega)}{2vp\,\omega-p^2} - \frac{p^2 \phi_-^{\rm WW}(\omega)}{(2vp\,\omega-p^2)^2} \,\bigg)   \, , \notag \\
    T_{PS}^{(e)} &= (vp) \,\frac{e_u f_B m_B g_s^2 C_F \langle \bar u u\rangle}{6 vp}
    \notag\\
    &\times\int_0^\infty d\omega\, \left\{\, \int_0^1 du \, \frac{u(2-3u)\phi_-^{\rm WW}(\omega)}{(2vp\,\omega u -p^2)^2}  + \frac{vp\,\omega\phi_-^{\rm WW}(\omega)}{p^2 (2vp\,\omega -p^2)^2}  +\frac{\phi_+(\omega)}{p^2(2vp\,\omega -p^2)} \, \right\} \, .  \label{eq:TPS56}
\end{align}
As an example, we apply the dispersive construction from Appendix~\ref{app:LCSR} to the pseudoscalar terms \eqref{eq:TPS56}. We then find the contribution to $\xi_P$ from each diagram to be
\begin{align}
    \xi_P^{(a)} &= \frac{e_u f_B m_B g_s^2 C_F \langle \bar u u \rangle}{24(vp)^2(m_\pi^2-p^2)} \,\Bigg( e^{m_\pi^2/M_P^2}\int_0^{\frac{s_{0,P}}{2vp}} d\omega \frac{\phi_-^{\rm WW}(\omega)}{\omega} \,\bigg[ e^{-2vp\,\omega/M_P^2} -1 \bigg]  \notag \\ 
     &\phantom{=}+ \int_{\frac{s_{0,P}}{2vp}}^\infty d\omega \,\frac{\phi_-^{\rm WW}(\omega)}{\omega}\, \bigg[ \frac{m_\pi^2-p^2}{2vp\,\omega-p^2} - e^{m_\pi^2/M_P^2} \bigg] \,\Bigg) \,, \notag \\ 
     \xi_P^{(b)} &=0 \, , \notag \\ 
     \xi_P^{(c)} &= \frac{e_u f_B m_B g_s^2 C_F \langle \bar u u \rangle}{12(vp)^2(m_\pi^2-p^2)}  \frac{e^{m_\pi^2/M_P^2}}{\lambda_B} \, , \notag \\ 
     \xi_P^{(d)} &=\frac{e_u f_B m_B g_s^2 C_F \langle \bar u u \rangle}{24(vp)^2(m_\pi^2-p^2)}\, \Bigg( e^{m_\pi^2/M_P^2}\int_0^{\frac{s_{0,P}}{2vp}} d\omega \frac{\phi_-^{\rm WW}(\omega)}{\omega} \bigg[ e^{-2vp\,\omega/M_P^2} -1 \bigg]  \notag \\ 
     &\phantom{=}+ \int_{\frac{s_{0,P}}{2vp}}^\infty d\omega \frac{\phi_-^{\rm WW}(\omega)}{\omega} \bigg[ \frac{m_\pi^2-p^2}{2vp\,\omega-p^2} - e^{m_\pi^2/M_P^2} \bigg] - \frac{e^{m_\pi^2/M_P^2}}{\lambda_B} \,\Bigg)  \, ,  \notag \\
     \xi_P^{(e)} &= - \frac{e_u f_B m_B g_s^2 C_F \langle \bar u u \rangle}{24(vp)^2(m_\pi^2-p^2)} \,\Bigg( e^{m_\pi^2/M_P^2}\int_0^{\frac{s_{0,P}}{2vp}} d\omega \frac{\phi_-^{\rm WW}(\omega)}{\omega} \bigg[ e^{-2vp\,\omega/M_P^2} -1 \bigg]  \notag \\ 
     &\phantom{=}+ \int_{\frac{s_{0,P}}{2vp}}^\infty d\omega \,\frac{\phi_-^{\rm WW}(\omega)}{\omega} \bigg[ \frac{m_\pi^2-p^2}{2vp\,\omega-p^2} - e^{m_\pi^2/M_P^2} \bigg] \, \Bigg) \, .
\end{align}
Summing the individual contributions yields the total result for $\xi_{P,\rm tw56}^{\rm soft}$. Including the vector-axialvector contributions, we obtain the soft twist-5,6 contributions
\begin{align}
     \xi_{\rm tw56}^{\rm soft} &=  \frac{e_u f_B m_B g_s^2 C_F \langle \bar u u \rangle}{48(vp)^2(m_\rho^2-p^2)} \,\Bigg( e^{m_\rho^2/M^2}\int_0^{\frac{s_0}{2vp}} d\omega \frac{\phi_-^{\rm WW}(\omega)}{\omega}  \bigg[ e^{-2vp\,\omega/M^2} -1 \bigg]  \notag \\* 
     &+ \int_{\frac{s_0}{2vp}}^\infty d\omega \,\frac{\phi_-^{\rm WW}(\omega)}{\omega} \bigg[ \frac{m_\rho^2-p^2}{2vp\,\omega-p^2} - e^{m_\rho^2/M^2} \bigg] -5 \,\frac{e^{m_\rho^2/M^2}}{\lambda_B} \,\Bigg) \, , \notag \\
     \Delta \xi_{\rm tw56}^{\rm soft} &= -\frac{e_u f_B m_B g_s^2 C_F \langle \bar u u \rangle}{48(vp)^2(m_\rho^2-p^2)\lambda_B}  e^{m_\rho^2/M^2} \; , 
     \notag \\
     \xi_{P,\rm tw56}^{\rm soft} &=  \frac{e_u f_B m_B g_s^2 C_F \langle \bar u u \rangle}{24(vp)^2(m_\pi^2-p^2)} \,\Bigg( e^{m_\pi^2/M_P^2}\int_0^{\frac{s_{0,P}}{2vp}} d\omega \frac{\phi_-^{\rm WW}(\omega)}{\omega} \bigg[ e^{-2vp\,\omega/M_P^2} -1 \bigg]  \notag \\ 
     &+ \int_{\frac{s_{0,P}}{2vp}}^\infty d\omega \,\frac{\phi_-^{\rm WW}(\omega)}{\omega} \bigg[ \frac{m_\pi^2-p^2}{2vp\,\omega-p^2} - e^{m_\pi^2/M_P^2} \bigg] + \frac{e^{m_\pi^2/M_P^2}}{\lambda_B} \,\Bigg)  \,. 
    \label{eq:xisoft56}
\end{align} 
In the limit $p^2\to 0$, the results for $\xi$ and $\Delta \xi$ reproduce the expressions given in Ref.~\cite{Beneke:2018wjp}.

In deriving~\eqref{eq:xisoft56}, we neglect contributions to the form factors beyond order $1/vp^2$. As an example, we can use the identity
\begin{align}
    \int_0^\infty \! \! d\omega \int_0^1 \! du \,\frac{u(2-3u) \phi_-^{\rm WW}(\omega)}{(2vp\,\omega u-p^2)^2}  = \frac{1}{2vp} \bigg[\! -\frac{\phi_-^{\rm WW}(0)}{2p^2}  + \! \int_0^\infty \!\! d\omega \int_0^1 \! du \frac{(2-3u) [\phi^{\rm WW}_-(\omega)]'}{(2vp\,\omega u-p^2)} \bigg ] \,,
\end{align}
where the second term in square brackets contributes to the form factors only at order $1/vp^3$, up to logarithms, and is therefore beyond our accuracy. Using
\begin{equation}
 \frac{d}{d\omega}\, \phi_-^{\rm WW}(\omega)=-\frac{\phi_+(\omega)}{\omega} \,,    
\end{equation}
we find
\begin{align}
    &\int_0^1 du~(2-3u) \int_0^\infty d\omega \frac{[\phi_-^{\rm WW}(\omega)]'}{2vp\,\omega u -p^2}  = - \int_0^1 du~(2-3u) \int_0^\infty d\omega \frac{\phi_+(\omega)}{\omega (2vp\,\omega u -p^2)} \, , \notag \\ 
    = \, &\frac{1}{2vp} \int_0^\infty \frac{d\omega}{\omega^2}~\phi_+(\omega) \bigg[ 3-\left( 2-3\frac{p^2}{2vp\,\omega}\right) \ln \bigg( \frac{2vp\,\omega-p^2}{-p^2} \bigg)  \bigg]  \sim {\cal O}\left(\frac{1}{vp} \right) . 
\end{align}

\section{Two-loop evolution of the \texorpdfstring{$B$}{B}-meson LCDA \texorpdfstring{$\phi_+$}{phi+}}
\label{app:twoloop}

The leading-twist LCDA $\phi_+(\omega;\mu)$ obeys the renormalization-group equation~\cite{Lange:2003ff,Braun:2019wyx,Galda:2020epp,Ji:2026jwu,Liu:2026ajj}
\begin{align}
    \frac{d}{d\ln \mu} \phi_+(\omega;\mu) = - \int_0^\infty d\omega'~\Gamma_+(\omega,\omega';\mu)\phi_+(\omega';\mu) \; , \label{eq:evolution2L}
\end{align}
with the anomalous dimension
\begin{align}
    \Gamma_+(\omega,\omega';\mu)=&\bigg[\Gamma_{\rm cusp}(\alpha_s) \ln \frac{\mu}{\omega} + \gamma_+(\alpha_s) \bigg] \delta(\omega-\omega') - \Gamma_{\rm cusp}(\alpha_s) \, \omega \Gamma(\omega,\omega') - \hat{\gamma}_+(\omega,\omega';\alpha_s) \; .
\end{align}
We expand the cusp and non-cusp anomalous dimensions entering the local term as
\begin{align}
    \Gamma_{\rm cusp}(\alpha_s) = \sum_{n=0}^\infty \Gamma_n \bigg( \frac{\alpha_s}{4\pi} \bigg)^{n+1} \; , \qquad \gamma_+(\alpha_s)= \sum_{n=0}^\infty \gamma_{+,n} \bigg( \frac{\alpha_s}{4\pi} \bigg)^{n+1} \;  .
\end{align}
The non-local terms involve the functions
\begin{align}
    \Gamma(\omega,\omega') &= \bigg[ \frac{\theta(\omega-\omega')}{\omega(\omega-\omega')} + \frac{\theta(\omega'-\omega)}{\omega'(\omega'-\omega)} \bigg]_+ \; , \nonumber \\
    \hat{\gamma}_+(\omega,\omega';\alpha_s) &= 4C_F \bigg( \frac{\alpha_s}{4\pi} \bigg)^2 \frac{\omega\theta(\omega'-\omega)}{\omega'(\omega'-\omega)} h\bigg( \frac{\omega}{\omega'} \bigg) \; , \label{eq:distributions}
\end{align}
where $h$ is defined by 
\begin{align}
    h(x) = \ln x \bigg[ \beta_0 +2C_F \bigg(  \ln x - \frac{1+x}{x} \ln (1-x) - \frac32 \bigg) \bigg] \; .
\end{align}
The plus-distribution in the first line of~\eqref{eq:distributions} is defined by replacing any test function $\phi(\omega')$ with $\phi(\omega')-\phi(\omega)$ under the integral.

We work at NNLL accuracy, retaining $\Gamma_{\rm cusp}$ through three loops and $\gamma_+$ through two loops. The corresponding coefficients are
\begin{align}
    \Gamma_0 &= \frac{16}{3} \;, \qquad \Gamma_1 = \frac{1072}{9} - \frac{16\pi^2}{3} - \frac{160}{27}n_f \; ,\qquad \nonumber \\
    \Gamma_2 &= 1960 - \frac{2144\pi^2}{9} +352 \zeta_3 +\frac{176\pi^4}{15} + \bigg(-\frac{5104}{27} + \frac{320\pi^2}{27} - \frac{832}{9}\zeta_3 \bigg) n_f - \frac{64}{81}n_f^2 \, ,
\end{align}
where $n_f$ denotes the number of active quark flavours and we have set $N_c=3$. The non-cusp coefficients read
\begin{align}
    \gamma_{+,0} = -\frac{8}{3} \; , \qquad \gamma_{+,1} = \frac{824}{27} - \frac{106\pi^2}{27} - \frac{200}{3} \zeta_3 + \bigg(-\frac{128}{81} + \frac{20\pi^2}{27} \bigg) n_f \; .
\end{align}
We use the three-loop expression 
\begin{align}
    \alpha_s(\mu) = \frac{4\pi}{\beta_0L} \bigg[ 1-\frac{\beta_1 \ln L}{\beta_0^2L} + \frac{\beta_1^2}{\beta_0^4 L^2} \bigg( \left( \ln L-\frac12 \right)^2 +\frac{\beta_2\beta_0}{\beta_1^2} -\frac54 \bigg)\bigg]  
\end{align}
for the strong coupling, where $L\equiv \ln(\mu^2/\Lambda_{\rm QCD}^2)$. The coefficients of the QCD beta function
\begin{align}
    \qquad \beta(\alpha_s) = -2\alpha_s \sum_{n=0}^\infty  \beta_n \bigg( \frac{\alpha_s}{4\pi} \bigg)^{n+1} 
\end{align}
are given by 
\begin{align}
    \beta_0 = 11-\frac23 n_f \; , \qquad \beta_1= 102 - \frac{38}{3} n_f \; , \qquad \beta_2 = \frac{2857}{2} - \frac{5033}{18}n_f + \frac{325}{54} n_f^2 \; .
\end{align}

\section{Higher-twist \texorpdfstring{$B$}{B}-meson LCDAs}\label{app:HT}

We follow the definitions and conventions for the higher-twist $B$-meson LCDAs in~\cite{Braun:2017liq}. For the phenomenological analysis, we adopt the following ansatz in terms of the leading-twist LCDA $\phi_+(\omega)$~\cite{Beneke:2018wjp}
\begin{align}
\phi_+(\omega) &=\omega f(\omega)\, ,\notag\\*
\phi_3(\omega_1,\omega_2) &= -\frac12\varkappa(\lambda_E^2-\lambda_H^2)\omega_1\omega_2^2 f'(\omega_1+\omega_2)\, ,\notag\\*
\phi_4(\omega_1,\omega_2) &=\frac12\varkappa (\lambda_E^2+\lambda_H^2)\omega_2^2 f(\omega_1+\omega_2)\, ,\label{eq:HTasz}
\end{align}
where $f(\omega)=e^{-\omega/\lambda_B}/\lambda_B^2$ for the exponential model and $f'(\omega)=df(\omega)/d\omega$. The normalization of the three-particle LCDAs and the equation of motion (EOM) imply
\begin{align}
    \varkappa^{-1} = \frac12\int^\infty_0 d\omega\,\omega^3f(\omega)  =\bar\Lambda^2 + \frac16(2\lambda_E^2+\lambda_H^2)\, ,
\end{align}
under the normalization condition $\int_0^\infty d\omega\,\phi_+(\omega)=1$ and assuming finite positive moments $\int_0^\infty d\omega\,\omega^k\phi_+(\omega)<\infty$ for $k=1,2,3,\ldots$.\footnote{These assumptions are valid at tree level, where the radiative tail that renders the positive moments divergent can be neglected.}  The HQET parameters $\lambda_E^2$ and $\lambda_H^2$ are associated with the chromoelectric and chromomagnetic fields, respectively. The higher-twist ansatz~\eqref{eq:HTasz} then implies
\begin{align}
[\psi_4+\widetilde\psi_4](\omega_1,\omega_2) = \varkappa (\lambda_E^2+\lambda_H^2)\omega_1\omega_2\,f(\omega_1+\omega_2)\, ,
\end{align}
using the operator relation given in Ref.~\cite{Beneke:2018wjp} with four-particle contributions neglected. This relation does not determine the difference $[\psi_4-\widetilde\psi_4](\omega_1,\omega_2)$. For simplicity, we assume that $\psi_4$ and $\widetilde\psi_4$ have the same momentum dependence and choose the ansatz
\begin{align}
    \psi_4(\omega_1,\omega_2) &= \varkappa \lambda_E^2 \omega_1\omega_2\,f(\omega_1+\omega_2) \; , \nonumber \\
    \widetilde\psi_4(\omega_1,\omega_2) &= \varkappa \lambda_H^2\omega_1\omega_2\,f(\omega_1+\omega_2) \; ,
\end{align}
which violates the EOM unless additional relations among the input parameters are imposed. We do not impose these relations here and accept the resulting violation as part of our model approximation, but expect its numerical impact to be small.

We write $\phi_-(\omega)=\phi_-^{\rm WW}(\omega)+\phi_-^{\rm t3}(\omega)$, where WW denotes the Wandzura--Wilczek contribution and $\phi_-^{\rm t3}$ the genuine twist-3 piece. For the ansatz~\eqref{eq:HTasz}, the EOM relations give
\begin{align}
\phi_-^{\rm WW}(\omega) &=\int^\infty_\omega d\rho\,f(\rho)\, ,\notag\\
\phi_-^{\rm t3}(\omega) &=\frac16\varkappa(\lambda_E^2-\lambda_H^2) \left[\omega^2f'(\omega) + 4\omega f(\omega) -2 \int^\infty_\omega d\rho\,f(\rho)\right]\, ,\notag\\
g_+^{\rm WW}(\omega) &= -\frac14\int^\infty_\omega d\rho\,\left(\rho \phi_-^{\rm WW}(\rho)+ 2(\bar\Lambda-\rho)\phi_+(\rho)\right)\notag\\
&=\frac18\int^\infty_\omega d\rho\, (\omega^2+3\rho^2-4\bar\Lambda\rho)f(\rho)\,.
\end{align}
The full twist-4 LCDA $g_+(\omega)=g_+^{\rm WW}(\omega)+g_+^{{\rm tw}34}(\omega)$ is obtained from the momentum-space EOM, which yields
\begin{align}
    g_+(\omega) &= \frac12 \int_0^\omega d\rho (\bar{\Lambda}-\rho)\phi_+(\rho) - \frac14 \int_0^\omega d\rho (\omega-\rho)[\phi_+(\rho)-\phi_-(\rho)] \nonumber \\*
    &+\frac12 \int_0^\omega d\omega_1 \int_{\omega-\omega_1}^\infty \frac{d\omega_2}{\omega_2^2} \big( \omega-\omega_1 -\omega_2\big)  \psi_4(\omega_1,\omega_2) \;.
\end{align}

\section{Dispersion relations and LCSR procedure for space-like \texorpdfstring{$p^2$}{p2}} 
\label{app:LCSR}

In this appendix, we explain the LCSR treatment of soft contributions at non-vanishing, space-like virtualities $p^2<0$. We illustrate the procedure for the left-handed form factor $F_L$, starting with the leading-twist contribution and then considering higher-twist examples. The same construction applies to $F_R$ and $F_P$.

At leading power and tree level, the left-handed form factor in~\eqref{eq:LPfactorization} computed in QCDF reads 
\begin{align}
   F_L^{\rm LP(LO)}(vp,p^2) &=  e_u f_B m_B \int_0^\infty d\omega\,  \frac{\phi_+(\omega)}{2vp\,\omega -p^2} =  \frac{e_u f_B m_B}{2vp}\int_0^\infty ds\,  \frac{\phi_+(s/(2vp))}{s -p^2}\,.  \label{eq:FLdisp}
\end{align}
 After changing variables to $s=2vp\,\omega$, we identify the QCDF spectral density as $\rho^{\rm QCDF}(s)=\phi_+(s/(2vp))$.
The form factor satisfies a dispersion relation in terms of 
the hadronic spectral density $\rho^{\rm had}(s)$. We model it by a resonance and, 
assuming quark-hadron duality above $s_0$, approximate the continuum above the effective threshold $s_0$ by $\rho^{\rm QCDF}(s)$. That is, 
\begin{align}
\rho^{\rm had}(s) = A \delta(s-m_\rho^2) + \theta(s-s_0) \rho^{\rm QCDF}(s) \,,
\label{eq:true}
\end{align}
where the coefficient $A$ is determined from the sum rule derived below. Replacing the QCDF spectral density in the dispersion relation~\eqref{eq:FLdisp} by the hadronic ansatz~\eqref{eq:true}, we obtain
\begin{align}
F_L(vp,p^2) = \frac{e_u f_B m_B}{2vp} \frac{A}{m_\rho^2-p^2}
+ \frac{e_u f_B m_B}{2vp}\int_{s_0}^\infty ds\, \frac{\phi_+(s/(2vp))}{s -p^2} \,,
\label{eq:step1}
\end{align}
and matching the hadronic representation~\eqref{eq:step1} to the QCD result~\eqref{eq:FLdisp}, we find 
\begin{align}
 \frac{e_u f_B m_B}{2vp} \frac{A}{m_\rho^2-p^2} =
  \frac{e_u f_B m_B}{2vp}\int_0^{s_0} ds\, \phi_+(s/(2vp)) \,\frac{1}{s-p^2} \,.
\label{step0}
\end{align} 

Next, we apply a Borel transformation in $p^2$, which introduces an exponential weight suppressing contributions from large $s$. Under this transformation, the denominators are replaced by $1/(s-p^2) \to \exp(-s/M^2)$ and $1/(m_\rho^2-p^2) \to \exp(-m_\rho^2/M^2)$, where $M^2$ is the Borel parameter. This gives
\begin{align}
\frac{e_u f_B m_B}{2vp} A e^{-m_\rho^2/M^2} =
\frac{e_u f_B m_B}{2vp}\int_0^{s_0} ds\, \phi_+(s/(2vp)) \,e^{-s/M^2} \,.
\label{eq:step2}
\end{align}
Within this approximation, the coefficient $A$ is given by
\begin{align}
A = \int_0^{s_0} ds\, \phi_+(s/(2vp)) \,e^{-(s-m_\rho^2)/M^2} \,.
\end{align}
Substituting this expression into~\eqref{eq:step1}, we obtain
\begin{align}
F_L(vp,p^2) &= \frac{e_u f_B m_B}{2vp} \frac{1}{m_\rho^2-p^2} \int_0^{s_0} ds\, \phi_+(s/(2vp))\, e^{-(s-m_\rho^2)/M^2} 
\notag\\*
&\quad
+ \frac{e_u f_B m_B}{2vp}\int_{s_0}^\infty ds\, \phi_+(s/(2vp)) \,\frac{1}{s -p^2}\,. 
\label{eq:dispFL}
\end{align}  
Adding and subtracting the second line with integration boundaries $[0,s_0]$, we find the decomposition $F_L(vp,p^2) = F_L^{\rm LP(LO)}(vp,p^2) + \xi_{L,\rm tw2}^{\rm soft(LO)}(vp,p^2)$, where the soft LO result is given in \eqref{eq:xi-soft-VA-LO}. For contributions with higher powers of the propagator denominator, such as $g_+(s/(2vp))/(s-p^2)^2$, we use integration by parts and then follow the same procedure as above. This works for all terms up to and including twist-3,4. 

For the twist-5 and twist-6 contributions, we refine the strategy above. For example, diagram (a) in \eqref{eq:TVW56} produces a contribution of the form 
\begin{align}
F_L(vp,p^2)\big|^{(a)}_{\rm tw56} &= - \frac{e_u f_B m_B g_s^2 C_F\langle \bar u u\rangle}{12 vp}\,\biggl\{
\frac{1}{-p^2} \int_0^\infty \! d\omega\, \frac{\phi_-^{\rm WW}(\omega)}{2vp\,\omega - p^2} \biggr\} \,.
\end{align}
To apply the dispersive prescription, we use the partial-fraction identity
\begin{align}
 \frac{1}{(-p^2)(2vp\,\omega - p^2)} = \frac{1}{2 vp\,\omega} 
\left[
 \frac{1}{-p^2} -  \frac{1}{2vp\,\omega - p^2}
\right] \,.
\end{align}
With this identity, the integrand of the displayed contribution becomes the difference of the factors $1/(-p^2)$ and $1/(2vp\,\omega-p^2)$. Whereas the latter is treated as above, the former has spectral support only at $s=0$ and therefore contributes entirely below the continuum threshold. For this isolated pole, the analogue of~\eqref{step0} reads 
\begin{align}
 \frac{A'}{m_\rho^2-p^2} = \frac{1}{-p^2} \,.
\label{eq:step3}
\end{align}
Applying the Borel transformation gives 
\begin{align}
 {A'} e^{-m_\rho^2/M^2} = 1 \qquad \Rightarrow \qquad A' = e^{m_\rho^2/M^2} \,.
\label{step3}
\end{align}  
Within this approximation, we therefore use the effective replacement
\begin{align}
  \frac{1}{-p^2}  \mapsto   \frac{e^{m_\rho^2/M^2}}{m_\rho^2-p^2} \,. 
\end{align}
Applying the dispersive prescription to the explicitly displayed term gives
\begin{align}
  F_L(vp,p^2)\big|^{(a)}_{\rm tw56} =&   - \frac{e_u f_B m_B g_s^2 C_F\langle \bar u u\rangle}{12 vp}\,
\Biggl\{\,
\int_0^{\frac{s_0}{2vp}} \frac{d\omega}{2 vp\,\omega}
\Big[
 \frac{1}{-p^2} -  \frac{1}{2vp\,\omega - p^2}
\Big] \,\phi_-^{\rm WW}(\omega) 
\notag\\&\quad
+
\int_{\frac{s_0}{2vp}}^\infty \frac{d\omega}{2 vp\,\omega}
\Big[
 \frac{1}{-p^2} -  \frac{1}{2vp\,\omega - p^2}
\Big] \,\phi_-^{\rm WW}(\omega)  
\,\Biggr\}
\notag\\[0.1cm]
\mapsto&\phantom{=}
 - \frac{e_u f_B m_B g_s^2 C_F\langle \bar u u\rangle}{12 vp}
\Biggl\{\,
\int_0^{\frac{s_0}{2vp}} \frac{d\omega}{2 vp\,\omega}
\Big[
 \frac{ e^{m_\rho^2/M^2} }{m_\rho^2-p^2} - \frac{e^{-(2 vp\,\omega-m_\rho^2)/M^2} }{m_\rho^2-p^2} 
\Big] \,\phi_-^{\rm WW}(\omega) 
\notag\\*
&\quad
+
\int_{\frac{s_0}{2vp}}^\infty \frac{d\omega}{2 vp\,\omega}
\Big[
 \frac{ e^{m_\rho^2/M^2} }{m_\rho^2-p^2} -  \frac{1}{2vp\,\omega - p^2}
\Big]\, \phi_-^{\rm WW}(\omega) \,\Biggr\}\,.
\end{align}
In the limit $p^2\to 0$, this contribution reproduces the first two terms inside the braces in the expression for $\xi^{\rm soft}_{\rm tw56}$ in~(4.19) of Ref.~\cite{Beneke:2018wjp}. 


\section{Pseudoscalar QCD sum rule}
\label{app:SPsumrule}
Suitable ranges of the continuum threshold $s_{0,P}$ and the Borel parameter $M_P^2$ for the pseudoscalar channel 
can  be inferred from the analysis of the QCD sum rule for the two-point vacuum correlation function
\begin{align}
 \Pi^{(5)}(q^2) = i\int d^4x\, e^{iqx} \langle 0| \mathcal{T}\{J_5(x), J^\dagger_5(0)\}|0\rangle \,,
\end{align}
where
\begin{align}
 J_5 &= \partial^\mu (\bar d \gamma_\mu\gamma_5 u) = (m_d+m_u) \bar d i\gamma_5 u\,.
\end{align}   
This sum rule is known to be rather problematic because of potentially large direct instanton contributions.
It was, however, studied in great detail in connection with the determination of light-quark masses using 
perturbative contributions known to the five-loop order and sophisticated models for the spectral function 
including several known resonances, see e.g. Refs.~\cite{Bijnens:1994ci,Chetyrkin:2005kn} and references therein.
In this work, we use a simplified model of the spectrum such that higher-mass resonances are included in the 
continuum contribution, so that the sum rule has to be reanalyzed.

The pseudoscalar sum rule is usually obtained by considering the dispersion relation with two 
subtractions that can be written as
\begin{align}
  \Pi^{(5)''}(q^2) &\equiv \left(\frac{d}{d q^2}\right)^2 \Pi^{(5)}(q^2) 
 = \frac{2}{\pi} \int_0^\infty \!ds\, \frac{\text{Im}\,\Pi^{(5)}(s)}{(s-q^2)^3} \,.
\end{align}
After Borel transformation, one obtains
\begin{align}
  \Pi^{(5)''}(M_P^2) \equiv \mathcal B_{M_P^2}\Big[ \Pi^{(5)''}(q^2)\Big]
= \frac{1}{\pi M_P^4} \int_0^\infty \!ds\, e^{-s/M_P^2} \text{Im}\,\Pi^{(5)}(s) \,,
\label{eq:PseudoscalarSumRule}
\end{align}
and using the simple ``resonance + continuum'' model for the spectrum and the vacuum-saturation approximation for the four-quark condensate, we obtain the sum rule
\begin{align}
 \frac{f_\pi^2 m_\pi^4 e^{-m_\pi^2/M_P^2}}{(m_u+m_d)^2}  &= \int_0^{s_{0,P}} \!ds\, e^{-s/M_P^2} \rho^{(5)}_{\rm OPE}(s)
\notag\\ &\quad
+ \frac18  \left[1+ a_s\left(\frac{11}{2} + 2 \gamma_E-2 \ln \frac{M_P^2}{\mu^2}\right)\right] \langle a_s G^2 \rangle 
+ \frac{1}{M_P^2} \frac{112}{27} \pi^2 a_s \langle \bar q q \rangle^2 \,,
\label{eq:PseudoscalarSumRule_final}
\end{align}
where $a_s = \frac{\alpha_s(\mu)}{\pi}$. 
The perturbative spectral density is known to the five-loop order \cite{Chetyrkin:2005kn},
\begin{align}
 \rho^{(5)}_{\rm OPE}(s) &= \frac{1}{\pi}\frac{\text{Im}\,\Pi^{(5)}(s)}{(m_u+m_d)^2}  
= \frac{3 s }{8\pi^2}\,\biggl\{1 + \sum_{k=1}^4 \tilde r_{0,k} a_s^k \biggr\} \,, 
\end{align}
where the first two coefficients are
\begin{align}
  \tilde r_{0,1} &= \frac{17}{3}- 2 L\,, 
\notag\\
  \tilde r_{0,2} &= \frac{9631}{144}- \frac{17}{12} \pi^2 - \frac{35}{2}\zeta_3 - \frac{95}{3} L + \frac{17}{4} L^2 \,, 
\end{align}
where $L = \ln(s/\mu^2)$. The expressions for $\tilde r_{0,3}$ and  $\tilde r_{0,4}$ are given in~(26) and~(27) of Ref.~\cite{Chetyrkin:2005kn}, respectively, with the obvious replacement $m_s\to m_d$. The corrections involving powers of the quark masses are tiny in our case, so that we neglect them. 

For the quark masses entering the sum rule~\eqref{eq:PseudoscalarSumRule_final}, we use the FLAG 2024 average~\cite{FlavourLatticeAveragingGroupFLAG:2024oxs},
\mbox{$\bar m_{ud}(2\,\mathrm{GeV})=3.427(51)\,\mathrm{MeV}$}
for $n_f=2+1+1$ in the $\overline{\mathrm{MS}}$ scheme,
where $\bar m_{ud}=(\bar m_u+\bar m_d)/2$.
We evaluate the running coupling using the Mathematica package
\textsf{RunDec.m}~\cite{Chetyrkin:2000yt}.
For this calculation we use 
$f_\pi = 130.7\,\text{MeV}$,
$\langle a_s G^2\rangle = 0.012\,\text{GeV}^4$ together with the quark condensate specified in Table~\ref{table:parameters}.

\begin{figure}[t]
\centerline{
\includegraphics[width=0.63\linewidth]
{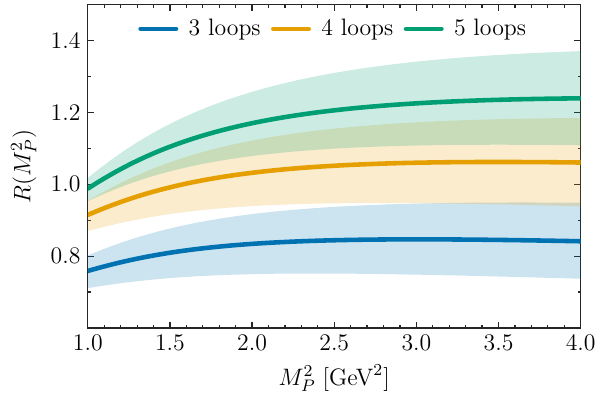}
}
\caption{Ratio $R(M_P^2)$ of the right-hand side to the left-hand side of the sum rule~\eqref{eq:PseudoscalarSumRule_final}, with the spectral density evaluated at three- (blue), four- (orange) and five-loop (green) order at the scale $\mu=M_P$. The curves are obtained with $s_{0,P}= 1.75\,\text{GeV}^2$, which we choose as the central value. The bands show the variation over the range $s_{0,P}\in[1.6,1.9]\,\mathrm{GeV}^2$.}
\label{figure:PseudoscalarSumRule}
\end{figure}

Figure~\ref{figure:PseudoscalarSumRule} shows the ratio $R(M_P^2)$ of the right-hand side to the left-hand side of the sum rule in~\eqref{eq:PseudoscalarSumRule_final}, as a function of the Borel parameter $M_P^2$ with the perturbative spectral density evaluated at three, four and five-loop order. The central curves correspond to $s_{0,P}=1.75\,\mathrm{GeV}^2$, while the bands show the variation over $s_{0,P}\in[1.6,1.9]\,\mathrm{GeV}^2$. The sizeable changes between successive loop orders indicate poor perturbative convergence at these scales, while the ratio remains approximately stable under variations of the Borel parameter around $M_P^2=2.5\,\mathrm{GeV}^2$. Based on this behaviour, we choose as central values for our $B$-decay study
\begin{align}
s_{0,P} &= 1.75\,\mathrm{GeV}^2 \,, \qquad M_P^2 = 2.5\,\mathrm{GeV}^2 \,.
\end{align}

\addcontentsline{toc}{section}{References}
\bibliography{references}

@article{Balitsky:1987bk,
    author = "Balitsky, I. I. and Braun, Vladimir M.",
    title = "{Evolution Equations for QCD String Operators}",
    reportNumber = "LENINGRAD-87-1351",
    doi = "10.1016/0550-3213(89)90168-5",
    journal = "Nucl. Phys. B",
    volume = "311",
    pages = "541--584",
    year = "1989"
}

@article{Bali:2018spj,
    author = {Bali, Gunnar S. and Braun, Vladimir M. and Gl{\"a}{\ss}le, Benjamin and G{\"o}ckeler, Meinulf and Gruber, Michael and Hutzler, Fabian and Korcyl, Piotr and Sch{\"a}fer, Andreas and Wein, Philipp and Zhang, Jian-Hui},
    title = "{Pion distribution amplitude from Euclidean correlation functions: Exploring universality and higher-twist effects}",
    eprint = "1807.06671",
    archivePrefix = "arXiv",
    primaryClass = "hep-lat",
    doi = "10.1103/PhysRevD.98.094507",
    journal = "Phys. Rev. D",
    volume = "98",
    number = "9",
    pages = "094507",
    year = "2018"
}

@article{Grozin:1996pq,
    author = "Grozin, A. G. and Neubert, M.",
    title = "{Asymptotics of heavy meson form-factors}",
    eprint = "hep-ph/9607366",
    archivePrefix = "arXiv",
    reportNumber = "BUDKER-INP-1996-45, BINP-96-45, CERN-TH-96-144",
    doi = "10.1103/PhysRevD.55.272",
    journal = "Phys. Rev. D",
    volume = "55",
    pages = "272--290",
    year = "1997"
}

@article{Beneke:1999br,
    author = "Beneke, M. and Buchalla, G. and Neubert, M. and Sachrajda, Christopher T.",
    title = "{QCD factorization for $B \to \pi\pi$ decays: Strong phases and CP violation in the heavy quark limit}",
    eprint = "hep-ph/9905312",
    archivePrefix = "arXiv",
    reportNumber = "SLAC-PUB-8146, CERN-TH-99-126, SHEP-99-04",
    doi = "10.1103/PhysRevLett.83.1914",
    journal = "Phys. Rev. Lett.",
    volume = "83",
    pages = "1914--1917",
    year = "1999"
}

@article{Chetyrkin:2000yt,
    author = "Chetyrkin, K. G. and K{\"u}hn, Johann H. and Steinhauser, M.",
    title = "{RunDec: A Mathematica package for running and decoupling of the strong coupling and quark masses}",
    eprint = "hep-ph/0004189",
    archivePrefix = "arXiv",
    reportNumber = "DESY-00-034, TTP-00-05",
    doi = "10.1016/S0010-4655(00)00155-7",
    journal = "Comput. Phys. Commun.",
    volume = "133",
    pages = "43--65",
    year = "2000"
}

@article{Beneke:2000ry,
    author = "Beneke, M. and Buchalla, G. and Neubert, M. and Sachrajda, Christopher T.",
    title = "{QCD factorization for exclusive, nonleptonic B meson decays: General arguments and the case of heavy light final states}",
    eprint = "hep-ph/0006124",
    archivePrefix = "arXiv",
    reportNumber = "CERN-TH-2000-159, CLNS-00-1675, PITHA-00-06, SHEP-00-06",
    doi = "10.1016/S0550-3213(00)00559-9",
    journal = "Nucl. Phys. B",
    volume = "591",
    pages = "313--418",
    year = "2000"
}

@article{Beneke:2000wa,
    author = "Beneke, M. and Feldmann, T.",
    title = "{Symmetry breaking corrections to heavy to light B meson form-factors at large recoil}",
    eprint = "hep-ph/0008255",
    archivePrefix = "arXiv",
    reportNumber = "PITHA-00-20",
    doi = "10.1016/S0550-3213(00)00585-X",
    journal = "Nucl. Phys. B",
    volume = "592",
    pages = "3--34",
    year = "2001"
}

@article{Beneke:2001ev,
    author = "Beneke, M. and Buchalla, G. and Neubert, M. and Sachrajda, Christopher T.",
    title = "{QCD factorization in $B \to \pi K,\pi\pi$ decays and extraction of Wolfenstein parameters}",
    eprint = "hep-ph/0104110",
    archivePrefix = "arXiv",
    reportNumber = "CERN-TH-2001-107, CLNS-01-1728, PITHA-01-01, SHEP-01-11",
    doi = "10.1016/S0550-3213(01)00251-6",
    journal = "Nucl. Phys. B",
    volume = "606",
    pages = "245--321",
    year = "2001"
}

@article{Lange:2003ff,
    author = "Lange, Bjorn O. and Neubert, Matthias",
    title = "{Renormalization group evolution of the B meson light cone distribution amplitude}",
    eprint = "hep-ph/0303082",
    archivePrefix = "arXiv",
    reportNumber = "CLNS-03-1822",
    doi = "10.1103/PhysRevLett.91.102001",
    journal = "Phys. Rev. Lett.",
    volume = "91",
    pages = "102001",
    year = "2003"
}

@article{Beneke:2003zv,
    author = "Beneke, Martin and Neubert, Matthias",
    title = "{QCD factorization for $B \to PP$ and $B \to PV$ decays}",
    eprint = "hep-ph/0308039",
    archivePrefix = "arXiv",
    reportNumber = "CLNS-03-1835, PITHA-03-06",
    doi = "10.1016/j.nuclphysb.2003.09.026",
    journal = "Nucl. Phys. B",
    volume = "675",
    pages = "333--415",
    year = "2003"
}

@article{Braun:2003wx,
    author = "Braun, V. M. and Ivanov, D. Yu. and Korchemsky, G. P.",
    title = "{The B meson distribution amplitude in QCD}",
    eprint = "hep-ph/0309330",
    archivePrefix = "arXiv",
    reportNumber = "LPT-ORSAY-03-63",
    doi = "10.1103/PhysRevD.69.034014",
    journal = "Phys. Rev. D",
    volume = "69",
    pages = "034014",
    year = "2004"
}

@article{Braun:2007wv,
    author = {Braun, V. and M{\"u}ller, Dieter},
    title = "{Exclusive processes in position space and the pion distribution amplitude}",
    eprint = "0709.1348",
    archivePrefix = "arXiv",
    primaryClass = "hep-ph",
    reportNumber = "IPPP-07-54, DCPT-07-108",
    doi = "10.1140/epjc/s10052-008-0608-4",
    journal = "Eur. Phys. J. C",
    volume = "55",
    pages = "349--361",
    year = "2008"
}

@article{Beneke:2009ek,
    author = "Beneke, M. and Huber, T. and Li, Xin-Qiang",
    title = "{NNLO vertex corrections to non-leptonic B decays: Tree amplitudes}",
    eprint = "0911.3655",
    archivePrefix = "arXiv",
    primaryClass = "hep-ph",
    reportNumber = "PITHA-09-28, SFB-CPP-09-106, SI-HEP-2009-17",
    doi = "10.1016/j.nuclphysb.2010.02.002",
    journal = "Nucl. Phys. B",
    volume = "832",
    pages = "109--151",
    year = "2010"
}

@article{Agaev:2010aq,
    author = "Agaev, S. S. and Braun, V. M. and Offen, N. and Porkert, F. A.",
    title = "{Light Cone Sum Rules for the $\pi^0\gamma^*\gamma$ Form Factor Revisited}",
    eprint = "1012.4671",
    archivePrefix = "arXiv",
    primaryClass = "hep-ph",
    doi = "10.1103/PhysRevD.83.054020",
    journal = "Phys. Rev. D",
    volume = "83",
    pages = "054020",
    year = "2011"
}

@article{Beneke:2011nf,
    author = "Beneke, M. and Rohrwild, J.",
    title = "{B meson distribution amplitude from $B \to \gamma \ell \nu$}",
    eprint = "1110.3228",
    archivePrefix = "arXiv",
    primaryClass = "hep-ph",
    reportNumber = "TTK-11-51, SFB-CPP-11-56",
    doi = "10.1140/epjc/s10052-011-1818-8",
    journal = "Eur. Phys. J. C",
    volume = "71",
    pages = "1818",
    year = "2011"
}

@article{Braun:2012kp,
    author = "Braun, V. M. and Khodjamirian, A.",
    title = "{Soft contribution to $B\to \gamma \ell \nu_\ell$ and the $B$-meson distribution amplitude}",
    eprint = "1210.4453",
    archivePrefix = "arXiv",
    primaryClass = "hep-ph",
    reportNumber = "SI-HEP-2012-19",
    doi = "10.1016/j.physletb.2012.11.047",
    journal = "Phys. Lett. B",
    volume = "718",
    pages = "1014--1019",
    year = "2013"
}

@article{Ji:2013dva,
    author = "Ji, Xiangdong",
    title = "{Parton Physics on a Euclidean Lattice}",
    eprint = "1305.1539",
    archivePrefix = "arXiv",
    primaryClass = "hep-ph",
    doi = "10.1103/PhysRevLett.110.262002",
    journal = "Phys. Rev. Lett.",
    volume = "110",
    pages = "262002",
    year = "2013"
}

@article{Ji:2014gla,
    author = "Ji, Xiangdong",
    title = "{Parton Physics from Large-Momentum Effective Field Theory}",
    eprint = "1404.6680",
    archivePrefix = "arXiv",
    primaryClass = "hep-ph",
    doi = "10.1007/s11433-014-5492-3",
    journal = "Sci. China Phys. Mech. Astron.",
    volume = "57",
    pages = "1407--1412",
    year = "2014"
}

@article{Braun:2017liq,
    author = "Braun, V. M. and Ji, Yao and Manashov, A. N.",
    title = "{Higher-twist B-meson Distribution Amplitudes in HQET}",
    eprint = "1703.02446",
    archivePrefix = "arXiv",
    primaryClass = "hep-ph",
    reportNumber = "DESY-17-037",
    doi = "10.1007/JHEP05(2017)022",
    journal = "JHEP",
    volume = "05",
    pages = "022",
    year = "2017"
}

@article{Zhang:2017bzy,
    author = "Zhang, Jian-Hui and Chen, Jiunn-Wei and Ji, Xiangdong and Jin, Luchang and Lin, Huey-Wen",
    title = "{Pion Distribution Amplitude from Lattice QCD}",
    eprint = "1702.00008",
    archivePrefix = "arXiv",
    primaryClass = "hep-lat",
    doi = "10.1103/PhysRevD.95.094514",
    journal = "Phys. Rev. D",
    volume = "95",
    number = "9",
    pages = "094514",
    year = "2017"
}

@article{Beneke:2018wjp,
    author = "Beneke, M. and Braun, V. M. and Ji, Yao and Wei, Yan-Bing",
    title = "{Radiative leptonic decay $B\to \gamma \ell \nu_\ell$ with subleading power corrections}",
    eprint = "1804.04962",
    archivePrefix = "arXiv",
    primaryClass = "hep-ph",
    reportNumber = "TUM-HEP-1135-18",
    doi = "10.1007/JHEP07(2018)154",
    journal = "JHEP",
    volume = "07",
    pages = "154",
    year = "2018"
}

@article{Belle:2018jqd,
    author = "Gelb, M. and others",
    collaboration = "Belle",
    title = "{Search for the rare decay of $B^+ \to \ell^{+} \nu_{\ell} \gamma$ with improved hadronic tagging}",
    eprint = "1810.12976",
    archivePrefix = "arXiv",
    primaryClass = "hep-ex",
    doi = "10.1103/PhysRevD.98.112016",
    journal = "Phys. Rev. D",
    volume = "98",
    number = "11",
    pages = "112016",
    year = "2018"
}

@article{Braun:2019wyx,
    author = "Braun, V. M. and Ji, Yao and Manashov, A. N.",
    title = "{Two-loop evolution equation for the B-meson distribution amplitude}",
    eprint = "1905.04498",
    archivePrefix = "arXiv",
    primaryClass = "hep-ph",
    reportNumber = "DESY-19-080",
    doi = "10.1103/PhysRevD.100.014023",
    journal = "Phys. Rev. D",
    volume = "100",
    number = "1",
    pages = "014023",
    year = "2019"
}

@article{Wang:2019msf,
    author = "Wang, Wei and Wang, Yu-Ming and Xu, Ji and Zhao, Shuai",
    title = "{$B$-meson light-cone distribution amplitude from Euclidean quantities}",
    eprint = "1908.09933",
    archivePrefix = "arXiv",
    primaryClass = "hep-ph",
    reportNumber = "JLAB-THY-19-3025",
    doi = "10.1103/PhysRevD.102.011502",
    journal = "Phys. Rev. D",
    volume = "102",
    number = "1",
    pages = "011502",
    year = "2020"
}

@article{Galda:2020epp,
    author = "Galda, Anne Mareike and Neubert, Matthias",
    title = "{Evolution of the $B$-Meson Light-Cone Distribution Amplitude in Laplace Space}",
    eprint = "2006.05428",
    archivePrefix = "arXiv",
    primaryClass = "hep-ph",
    reportNumber = "MITP/20-031",
    doi = "10.1103/PhysRevD.102.071501",
    journal = "Phys. Rev. D",
    volume = "102",
    pages = "071501",
    year = "2020"
}

@article{Zhao:2020bsx,
    author = "Zhao, Shuai and Radyushkin, Anatoly V.",
    title = "{$B$-meson Ioffe-time distribution amplitude at short distances}",
    eprint = "2006.05663",
    archivePrefix = "arXiv",
    primaryClass = "hep-ph",
    reportNumber = "JLAB-THY-20-3205",
    doi = "10.1103/PhysRevD.103.054022",
    journal = "Phys. Rev. D",
    volume = "103",
    number = "5",
    pages = "054022",
    year = "2021"
}

@article{Xu:2022guw,
    author = "Xu, Ji and Zhang, Xi-Ruo",
    title = "{Matching the B-meson quasidistribution amplitude in the RI/MOM scheme}",
    eprint = "2209.10719",
    archivePrefix = "arXiv",
    primaryClass = "hep-ph",
    doi = "10.1103/PhysRevD.106.114019",
    journal = "Phys. Rev. D",
    volume = "106",
    number = "11",
    pages = "114019",
    year = "2022"
}

@article{Desiderio:2020oej,
    author = "Desiderio, A. and others",
    title = "{First lattice calculation of radiative leptonic decay rates of pseudoscalar mesons}",
    eprint = "2006.05358",
    archivePrefix = "arXiv",
    primaryClass = "hep-lat",
    doi = "10.1103/PhysRevD.103.014502",
    journal = "Phys. Rev. D",
    volume = "103",
    number = "1",
    pages = "014502",
    year = "2021"
}

@article{Beneke:2021rjf,
    author = {Beneke, Martin and B{\"o}er, Philipp and Rigatos, Panagiotis and Vos, Kimberley Keri},
    title = "{QCD factorization of the four-lepton decay $B^-\rightarrow \ell \bar{\nu }_\ell \ell ^{(\prime )} \bar{\ell }^{(\prime )}$}",
    eprint = "2102.10060",
    archivePrefix = "arXiv",
    primaryClass = "hep-ph",
    reportNumber = "TUM-HEP-1317/21, Nikhef-2021-009",
    doi = "10.1140/epjc/s10052-021-09388-y",
    journal = "Eur. Phys. J. C",
    volume = "81",
    number = "7",
    pages = "638",
    year = "2021"
}

@article{Wang:2021yrr,
    author = "Wang, Chao and Wang, Yu-Ming and Wei, Yan-Bing",
    title = "{QCD factorization for the four-body leptonic B-meson decays}",
    eprint = "2111.11811",
    archivePrefix = "arXiv",
    primaryClass = "hep-ph",
    reportNumber = "TUM-HEP-1332/21",
    doi = "10.1007/JHEP02(2022)141",
    journal = "JHEP",
    volume = "02",
    pages = "141",
    year = "2022"
}

@article{Bharucha:2021zay,
    author = "Bharucha, Aoife and Kindra, Bharti and Mahajan, Namit",
    title = "{Probing the structure of the $B$ meson with $B\to\ell\ell\ell'\nu$}",
    eprint = "2102.03193",
    archivePrefix = "arXiv",
    primaryClass = "hep-ph",
    reportNumber = "INT-PUB-21-003",
    month = "2",
    year = "2021"
}

@article{LatticeParton:2022zqc,
    author = "Hua, Jun and others",
    collaboration = "Lattice Parton",
    title = "{Pion and Kaon Distribution Amplitudes from Lattice QCD}",
    eprint = "2201.09173",
    archivePrefix = "arXiv",
    primaryClass = "hep-lat",
    doi = "10.1103/PhysRevLett.129.132001",
    journal = "Phys. Rev. Lett.",
    volume = "129",
    number = "13",
    pages = "132001",
    year = "2022"
}

@article{Cui:2023yuq,
    author = "Cui, Bo-Yan and Shen, Yue-Long and Wang, Chao and Wei, Yan-Bing",
    title = "{QCD factorization for the $B \rightarrow \gamma \ell \nu _{\ell }$ decay beyond leading power}",
    eprint = "2308.16436",
    archivePrefix = "arXiv",
    primaryClass = "hep-ph",
    doi = "10.1140/epjc/s10052-025-14772-z",
    journal = "Eur. Phys. J. C",
    volume = "85",
    number = "9",
    pages = "1052",
    year = "2025"
}

@article{Beneke:2023nmj,
    author = "Beneke, Martin and Finauri, Gael and Vos, K. Keri and Wei, Yanbing",
    title = "{QCD light-cone distribution amplitudes of heavy mesons from boosted HQET}",
    eprint = "2305.06401",
    archivePrefix = "arXiv",
    primaryClass = "hep-ph",
    reportNumber = "TUM-HEP-1455/23, Nikhef-2023-003",
    doi = "10.1007/JHEP09(2023)066",
    journal = "JHEP",
    volume = "09",
    pages = "066",
    year = "2023"
}

@article{Han:2023pgf,
    author = {Han, Xue-Ying and Lu, Long-Shun and L{\"u}, Cai-Dian and Shen, Yue-Long and Shi, Bo-Xuan},
    title = "{Next-to-leading order QCD corrections to the form factors of $B$ to scalar meson decays}",
    eprint = "2309.05631",
    archivePrefix = "arXiv",
    primaryClass = "hep-ph",
    doi = "10.1007/JHEP11(2023)091",
    journal = "JHEP",
    volume = "11",
    pages = "091",
    year = "2023"
}

@article{Giusti:2023pot,
    author = "Giusti, Davide and Kane, Christopher F. and Lehner, Christoph and Meinel, Stefan and Soni, Amarjit",
    title = "{Methods for high-precision determinations of radiative-leptonic decay form factors using lattice QCD}",
    eprint = "2302.01298",
    archivePrefix = "arXiv",
    primaryClass = "hep-lat",
    doi = "10.1103/PhysRevD.107.074507",
    journal = "Phys. Rev. D",
    volume = "107",
    number = "7",
    pages = "074507",
    year = "2023"
}

@article{Radyushkin:2017cyf,
    author = "Radyushkin, A. V.",
    title = "{Quasi-parton distribution functions, momentum distributions, and pseudo-parton distribution functions}",
    eprint = "1705.01488",
    archivePrefix = "arXiv",
    primaryClass = "hep-ph",
    reportNumber = "JLAB-THY-17-2455",
    doi = "10.1103/PhysRevD.96.034025",
    journal = "Phys. Rev. D",
    volume = "96",
    number = "3",
    pages = "034025",
    year = "2017"
}

@article{Kovner:2024pwl,
    author = "Kovner, Daniel and Karpie, Joe and Orginos, Konstantinos and Radyushkin, Anatoly and Zafeiropoulos, Savvas",
    collaboration = "HadStruc",
    title = "{Extracting the Pion Distribution Amplitude from Lattice QCD through Pseudo-Distributions}",
    eprint = "2401.06858",
    archivePrefix = "arXiv",
    primaryClass = "hep-lat",
    reportNumber = "JLAB-THY-24-3982",
    doi = "10.22323/1.453.0300",
    journal = "PoS",
    volume = "LATTICE2023",
    pages = "300",
    year = "2024"
}

@article{Baker:2024zcd,
    author = {Baker, Ethan and Bollweg, Dennis and Boyle, Peter and Clo{\"e}t, Ian and Gao, Xiang and Mukherjee, Swagato and Petreczky, Peter and Zhang, Rui and Zhao, Yong},
    title = "{Lattice QCD calculation of the pion distribution amplitude with domain wall fermions at physical pion mass}",
    eprint = "2405.20120",
    archivePrefix = "arXiv",
    primaryClass = "hep-lat",
    doi = "10.1007/JHEP07(2024)211",
    journal = "JHEP",
    volume = "07",
    pages = "211",
    year = "2024"
}

@article{Han:2024fkr,
    author = {Han, Xue-Ying and Hua, Jun and Ji, Xiangdong and L{\"u}, Cai-Dian and Wang, Wei and Xu, Ji and Zhang, Qi-An and Zhao, Shuai},
    title = "{Realistic method to access heavy meson light-cone distribution amplitudes from first-principle}",
    eprint = "2403.17492",
    archivePrefix = "arXiv",
    primaryClass = "hep-ph",
    doi = "10.1103/2t8s-w8t6",
    journal = "Phys. Rev. D",
    volume = "111",
    number = "11",
    pages = "L111503",
    year = "2025"
}

@article{Giusti:2025ibe,
    author = "Giusti, Davide and Kane, Christopher F. and Lehner, Christoph and Meinel, Stefan and Soni, Amarjit",
    title = "{Efficient lattice QCD computation of radiative-leptonic-decay form factors at multiple positive and negative photon virtualities}",
    eprint = "2505.11757",
    archivePrefix = "arXiv",
    primaryClass = "hep-lat",
    doi = "10.1103/2pzm-v26v",
    journal = "Phys. Rev. D",
    volume = "112",
    number = "5",
    pages = "054507",
    year = "2025"
}

@article{LatticeParton:2024zko,
    author = "Han, Xue-Ying and others",
    collaboration = "Lattice Parton",
    title = "{Calculation of heavy meson light-cone distribution amplitudes from lattice QCD}",
    eprint = "2410.18654",
    archivePrefix = "arXiv",
    primaryClass = "hep-lat",
    doi = "10.1103/PhysRevD.111.034503",
    journal = "Phys. Rev. D",
    volume = "111",
    number = "3",
    pages = "034503",
    year = "2025"
}

@article{Bharucha:2026bwx,
    author = "Bharucha, Aoife and van Dyk, Danny and Vel{\'a}squez, Eduardo",
    title = "{On soft contributions to the $B^-\to\gamma^*$ form factors}",
    eprint = "2602.08623",
    archivePrefix = "arXiv",
    primaryClass = "hep-ph",
    reportNumber = "IPPP/26/09",
    doi = "10.1007/JHEP06(2026)064",
    journal = "JHEP",
    volume = "06",
    pages = "064",
    year = "2026"
}

@article{Gao:2026wki,
    author = "Gao, Hao-Fei and others",
    collaboration = "LPC",
    title = "{Determination of heavy meson light-cone distribution amplitudes: theoretical framework and lattice simulations}",
    eprint = "2604.25802",
    archivePrefix = "arXiv",
    primaryClass = "hep-lat",
    month = "4",
    year = "2026"
}

@article{LHCb:2026clt,
    author = "Aaij, Roel and others",
    collaboration = "LHCb",
    title = "{Search for the decays $B^+_{(c)} \to \mu^+ \nu_\mu \gamma$}",
    eprint = "2607.12825",
    archivePrefix = "arXiv",
    primaryClass = "hep-ex",
    reportNumber = "LHCb-PAPER-2026-020,CERN-EP-2026-179",
    month = "7",
    year = "2026"
}

@article{LPC:2026ffe,
    author = "Han, Xue-Ying and others",
    collaboration = "LPC",
    title = "{Continuum-Limit HQET LCDAs from Lattice QCD for Tightening B Decay Uncertainties}",
    eprint = "2605.10946",
    archivePrefix = "arXiv",
    primaryClass = "hep-lat",
    month = "4",
    year = "2026"
}

@article{Khodjamirian:1997tk,
    author = "Khodjamirian, Alexander",
    title = "{Form-factors of $\gamma^*\rho\to\pi$ and $\gamma^*\gamma\to\pi^0$ transitions and light cone sum rules}",
    eprint = "hep-ph/9712451",
    archivePrefix = "arXiv",
    reportNumber = "WUE-ITP-97-051",
    doi = "10.1007/s100520050357",
    journal = "Eur. Phys. J. C",
    volume = "6",
    pages = "477--484",
    year = "1999"
}

@article{Mikhailov:2016klg,
    author = "Mikhailov, S. V. and Pimikov, A. V. and Stefanis, N. G.",
    title = "{Systematic estimation of theoretical uncertainties in the calculation of the pion-photon transition form factor using light-cone sum rules}",
    eprint = "1604.06391",
    archivePrefix = "arXiv",
    primaryClass = "hep-ph",
    reportNumber = "RUB-TPII-01-2016",
    doi = "10.1103/PhysRevD.93.114018",
    journal = "Phys. Rev. D",
    volume = "93",
    number = "11",
    pages = "114018",
    year = "2016"
}

@article{Shifman:1978bx,
    author = "Shifman, Mikhail A. and Vainshtein, A. I. and Zakharov, Valentin I.",
    title = "{QCD and Resonance Physics. Theoretical Foundations}",
    reportNumber = "ITEP-73-1978, ITEP-80-1978",
    doi = "10.1016/0550-3213(79)90022-1",
    journal = "Nucl. Phys. B",
    volume = "147",
    pages = "385--447",
    year = "1979"
}

@article{Bijnens:1994ci,
    author = "Bijnens, Johan and Prades, Joaquim and de Rafael, Eduardo",
    title = "{Light quark masses in QCD}",
    eprint = "hep-ph/9411285",
    archivePrefix = "arXiv",
    reportNumber = "CPT-94-PE-3097, NORDITA-94-62",
    doi = "10.1016/0370-2693(95)00105-T",
    journal = "Phys. Lett. B",
    volume = "348",
    pages = "226--238",
    year = "1995"
}

@article{Chetyrkin:2005kn,
    author = "Chetyrkin, K. G. and Khodjamirian, A.",
    title = "{Strange quark mass from pseudoscalar sum rule with $O(\alpha_s^4)$ accuracy}",
    eprint = "hep-ph/0512295",
    archivePrefix = "arXiv",
    reportNumber = "TTP05-29, SI-HEP-2005-15, SFB-CPP-05-84",
    doi = "10.1140/epjc/s2006-02508-8",
    journal = "Eur. Phys. J. C",
    volume = "46",
    pages = "721--728",
    year = "2006"
}

@article{FlavourLatticeAveragingGroupFLAG:2024oxs,
    author = "Aoki, Y. and others",
    collaboration = "Flavour Lattice Averaging Group (FLAG)",
    title = "{FLAG review 2024}",
    eprint = "2411.04268",
    archivePrefix = "arXiv",
    primaryClass = "hep-lat",
    reportNumber = "CERN-TH-2024-192, FERMILAB-PUB-24-0785-T",
    doi = "10.1103/nfzp-p5dn",
    journal = "Phys. Rev. D",
    volume = "113",
    number = "1",
    pages = "014508",
    year = "2026"
}

@article{Janowski:2021yvz,
    author = "Janowski, Tadeusz and Pullin, Ben and Zwicky, Roman",
    title = "{Charged and neutral $ {\overline{B}}_{u,d,s} $ $\to \gamma$ form factors from light cone sum rules at NLO}",
    eprint = "2106.13616",
    archivePrefix = "arXiv",
    primaryClass = "hep-ph",
    reportNumber = "CP3-Origins-2020-14 DNRF90",
    doi = "10.1007/JHEP12(2021)008",
    journal = "JHEP",
    volume = "12",
    pages = "008",
    year = "2021"
}

@article{Descotes-Genon:2002crx,
    author = "Descotes-Genon, S. and Sachrajda, C. T.",
    title = "{Factorization, the light-cone distribution amplitude of the $B$-meson and the radiative decay $B \to \gamma \ell \nu_\ell$}",
    eprint = "hep-ph/0209216",
    archivePrefix = "arXiv",
    reportNumber = "CERN-TH-2002-228, SHEP-02-16",
    doi = "10.1016/S0550-3213(02)01066-0",
    journal = "Nucl. Phys. B",
    volume = "650",
    pages = "356--390",
    year = "2003"
}

@article{Lunghi:2002ju,
    author = "Lunghi, Enrico and Pirjol, Dan and Wyler, Daniel",
    title = "{Factorization in leptonic radiative $B \to \gamma e\nu$ decays}",
    eprint = "hep-ph/0210091",
    archivePrefix = "arXiv",
    reportNumber = "ZU-TH-17-02",
    doi = "10.1016/S0550-3213(02)01032-5",
    journal = "Nucl. Phys. B",
    volume = "649",
    pages = "349--364",
    year = "2003"
}

@article{Bosch:2003fc,
    author = "Bosch, S. W. and Hill, R. J. and Lange, B. O. and Neubert, M.",
    title = "{Factorization and Sudakov resummation in leptonic radiative B decay}",
    eprint = "hep-ph/0301123",
    archivePrefix = "arXiv",
    reportNumber = "SLAC-PUB-9625, CLNS-03-1817",
    doi = "10.1103/PhysRevD.67.094014",
    journal = "Phys. Rev. D",
    volume = "67",
    pages = "094014",
    year = "2003"
}

@article{Wang:2016qii,
    author = "Wang, Yu-Ming",
    title = "{Factorization and dispersion relations for radiative leptonic $B$ decay}",
    eprint = "1606.03080",
    archivePrefix = "arXiv",
    primaryClass = "hep-ph",
    reportNumber = "UWTHPH-2016-10",
    doi = "10.1007/JHEP09(2016)159",
    journal = "JHEP",
    volume = "09",
    pages = "159",
    year = "2016"
}

@article{Wang:2018wfj,
    author = "Wang, Yu-Ming and Shen, Yue-Long",
    title = "{Subleading-power corrections to the radiative leptonic $B \to \gamma \ell \nu$ decay in QCD}",
    eprint = "1803.06667",
    archivePrefix = "arXiv",
    primaryClass = "hep-ph",
    doi = "10.1007/JHEP05(2018)184",
    journal = "JHEP",
    volume = "05",
    pages = "184",
    year = "2018"
}

@article{Ji:2026jwu,
    author = "Ji, Yao and Shi, Bo-Xuan and Wang, Xing and Wang, Yu-Ming",
    title = "{Three-Loop Evolution for Soft Functions of Exclusive $B$-Meson and Higgs Decays}",
    eprint = "2611.18204",
    archivePrefix = "arXiv",
    primaryClass = "hep-ph",
    month = "11",
    year = "2026"
}

@article{Liu:2026ajj,
    author = "Liu, Ze Long and Tang, Guang and Wang, Zhe-Yu",
    title = "{RG evolution of the $B$-meson LCDA and radiative jet function at three loops}",
    eprint = "2611.18206",
    archivePrefix = "arXiv",
    primaryClass = "hep-ph",
    month = "11",
    year = "2026"
}

@article{Bauer:2000yr,
    author = "Bauer, Christian W. and Fleming, Sean and Pirjol, Dan and Stewart, Iain W.",
    title = "{An Effective field theory for collinear and soft gluons: Heavy to light decays}",
    eprint = "hep-ph/0011336",
    archivePrefix = "arXiv",
    reportNumber = "UCSD-PTH-00-28",
    doi = "10.1103/PhysRevD.63.114020",
    journal = "Phys. Rev. D",
    volume = "63",
    pages = "114020",
    year = "2001"
}

@article{Beneke:2004rc,
    author = "Beneke, M. and Kiyo, Y. and Yang, D. s.",
    title = "{Loop corrections to subleading heavy quark currents in SCET}",
    eprint = "hep-ph/0402241",
    archivePrefix = "arXiv",
    reportNumber = "PITHA-04-05",
    doi = "10.1016/j.nuclphysb.2004.05.018",
    journal = "Nucl. Phys. B",
    volume = "692",
    pages = "232--248",
    year = "2004"
}

@article{LatticeParton:2026hce,
    author = {Wang, Ji-Hao and Cai, Mengchu and Hua, Jun and Ji, Xiangdong and Liang, Jian and Sch{\"a}fer, Andreas and Wang, Wei and Yang, Yi-Bo and Zhang, Jian-Hui and Zhang, Qi-An},
    collaboration = "Lattice Parton",
    title = "{Precise Determination of Pion and Kaon Distribution Amplitudes from Lattice QCD}",
    eprint = "2612.31533",
    archivePrefix = "arXiv",
    primaryClass = "hep-lat",
    month = "12",
    year = "2026"
}

\end{document}